\documentclass[aps,superscriptaddress,onecolumn,showpacs,longbibliography]{revtex4-2}
\usepackage{graphicx} 
\usepackage{amsmath}
\usepackage{amssymb}
\usepackage{braket}

\usepackage{float}
\usepackage{subcaption}
\usepackage{tabularx}
\usepackage{multirow}
\usepackage{color}
\usepackage{xcolor}
\usepackage{comment}

\usepackage{bbold}

\newcommand{\chg}[1]{\textcolor{blue}{#1}}

\definecolor{myblue1}{RGB}{22, 97, 163}

\newenvironment{Figure}
  {\par\medskip\noindent\minipage{\linewidth}}
  {\endminipage\par\medskip}
\begin{document}
\title{Transfer of quadrature squeezing via molecular modulation in hydrogen-filled hollow-core anti-resonant fibers}
\author{Miriam Lazo}
\affiliation{Department of Physical Chemistry, University of the Basque Country EHU, Apartado 644, 48080 Bilbao, Spain}

\author{Arturo Mena}
\affiliation{Department of Communications Engineering, Engineering School of Bilbao, University of the Basque Country EHU, Torres Quevedo 1, 48013 Bilbao, Spain}

\author{Tasio Gonzalez-Raya}
\affiliation{Basque Center for Applied Mathematics (BCAM), Alameda de Mazarredo 14, 48009 Bilbao, Spain}
\affiliation{Dipartimento Interuniversitario di Fisica, Politecnico di Bari, 70126 Bari, Italy}

\author{David Novoa}
\affiliation{Department of Communications Engineering, Engineering School of Bilbao, University of the Basque Country EHU, Torres Quevedo 1, 48013 Bilbao, Spain}
\affiliation{EHU Quantum Center, University of the Basque Country EHU, Apartado 644, 48080 Bilbao, Spain}
\affiliation{IKERBASQUE, Basque Foundation for Science, Plaza Euskadi 5, 48009 Bilbao, Spain}

\author{Mikel Sanz}
\affiliation{Department of Physical Chemistry, University of the Basque Country EHU, Apartado 644, 48080 Bilbao, Spain}
\affiliation{EHU Quantum Center, University of the Basque Country EHU, Apartado 644, 48080 Bilbao, Spain}
\affiliation{Basque Center for Applied Mathematics (BCAM), Alameda de Mazarredo 14, 48009 Bilbao, Spain}

\maketitle

\section*{Abstract}

Squeezed states of light are central to quantum metrology and quantum technologies, and recent advances in their generation have enabled squeezing in states with large photon numbers. However, the techniques used to produce such states, such as parametric down-conversion, restrict the accessible frequencies, which limits their use across quantum platforms operating at different frequencies and makes frequency transduction essential. Molecular modulation in gas-filled hollow-core anti-resonant fibers has emerged as a promising frequency-conversion method: pump pulses excite by stimulated Raman scattering a coherence wave of molecular oscillations that can efficiently up- or down-convert arbitrary light fields without threshold. In this work, we show theoretically that this technique is able to efficiently transfer the quadrature squeezing of a squeezed vacuum state into the converted frequency. We derive analytical expressions for the minimum variance of the converted frequency mode, which reveal an optimal input squeezing for each coherence-wave amplitude. Squeezing beyond 40 dB below the vacuum level is predicted over fiber lengths of a few meters, in agreement with numerical simulations. These results establish gas-filled anti-resonant fibers as a promising platform for frequency-tailored squeezed light.

\section{Introduction}
Quantum states of light play a major role in quantum technologies, as photons are very efficient and reliable carriers of quantum information. Among such states, squeezed states \cite{walls1983squeezed, lvovsky2015squeezed, schnabel2017squeezed, lawrie2019quantum} are of special importance, since the reduced uncertainty in one of the quadratures \cite{loudon1987squeezed} provides the quantum advantage obtained in several quantum metrology protocols, such as quantum illumination \cite{tan2008quantum, navarro2026squeezing}, optical imaging \cite{treps2002surpassing}, and the detection of gravitational waves \cite{tse2019quantum}. On the other hand, the combination of reduced fluctuations in one of the quadratures with a high expectation value of the number of photons can give rise to bright squeezed vacuum states featuring low-probability oscillations containing up to $\approx10^{13}$ photons \cite{chekhova2015bright, sharapova2020properties}. While these states are relevant in many disparate fields from light source development \cite{lemieux2019primarysource} to strong-field science \cite{rasputnyi2024hhgbsv,lemieux2024photonbunching}, their full potential is still to be unleashed since their spectral properties are usually restricted to the near-infrared due to the transparency and stringent phase-matching conditions imposed by the nonlinear crystals, as well as the availability of suitable pump sources. Hence, strategies based on nonlinear conversion to faithfully transfer this reduced quadrature uncertainty across different spectral regions would be desirable, since different quantum systems may operate optimally at very distinct frequencies.

Frequency conversion of quantum light states has been a topic of intense research for several decades, pioneered in \cite{huang1992observation} with the first report of correlation-preserving nonlinear conversion of nonclassical light. Since then, quantum frequency conversion has been applied to many different quantum sources, including squeezed states through sum-frequency generation in bulk crystals \cite{vollmer2014quantum}. In that first report and others related  \cite{baune2015strongly}, squeezed vacuum light was converted from \(1550\ \text{nm}\) to \(532\ \text{nm}\), bridging, for the first time to our best knowledge, the near-infrared and visible domains in the context of squeezing. Following these initial steps, further efforts were made to extend this technique to the conversion of continuous-variable entangled states \cite{liu2015quantum}, broadband squeezed light \cite{presutti2024highly,kerdoncuff2021quantum}, as well as using the complementary approach of difference-frequency generation to convert squeezed light from \(532\ \text{nm}\) to \(810\ \text{nm}\) \cite{kong2014quantum}. As mentioned above, all these works have in common the use of nonlinear crystals to facilitate the quantum conversion process, which can be limiting in terms of damage threshold, spectral coverage and potential induction of noise due to the onset of parasitic effects such as Raman scattering and fluorescence.

As an alternative to bulk media, hollow-core anti-resonant optical fibers (ARFs) have recently stood out as a promising platform both for efficiently guiding quantum light with low latency \cite{antesberger2024distribution} and for performing frequency conversion processes by leveraging light--matter interactions inside the fiber core filled with molecular gases \cite{tyumenev2022tunable}. ARFs have the unique ability to guide broadband with attenuation below \(0.1\text{ dB}/\text{km}\) \cite{renaudier2022devices, jasion20220, petrovich2025broadband, numkam2023loss}, the lowest ever achieved in a waveguide, offering the possibility of operating in a single platform at frequencies ranging from the ultraviolet to the mid-infrared \cite{elu2021SC}. Additionally, the low overlap of the guided light with the fiber microstructure greatly reduces parasitic noise channels while rising the damage threshold, thereby enabling guidance of high light intensities \cite{wei2017negative} at the levels attainable by bright squeezed vacuum.

In 2022, the first demonstration of correlation-preserving frequency conversion of quantum light in ARFs was reported \cite{tyumenev2022tunable}. Using the technique of thresholdless Raman molecular modulation in a hydrogen-filled ARF \cite{mridha2019thresholdless}, up-conversion efficiencies up to 70\% were obtained for the idler component of a biphoton pair. This was possible owing to the tight confinement of both light and matter in a hollow channel only tens of micrometers wide  over long interaction lengths. Following this seminal work, subsequent theoretical and experimental studies focused on the ability of fiber-based molecular modulation to preserve other properties such as entanglement \cite{gonzalez2025entanglement} and statistical photon-number distributions \cite{mena2026}. However, the question of whether a key quantum property such as squeezing can also be efficiently transferred upon frequency conversion using this technique has remained unanswered.

\begin{figure}
\centering
 \includegraphics[width=0.85\linewidth]{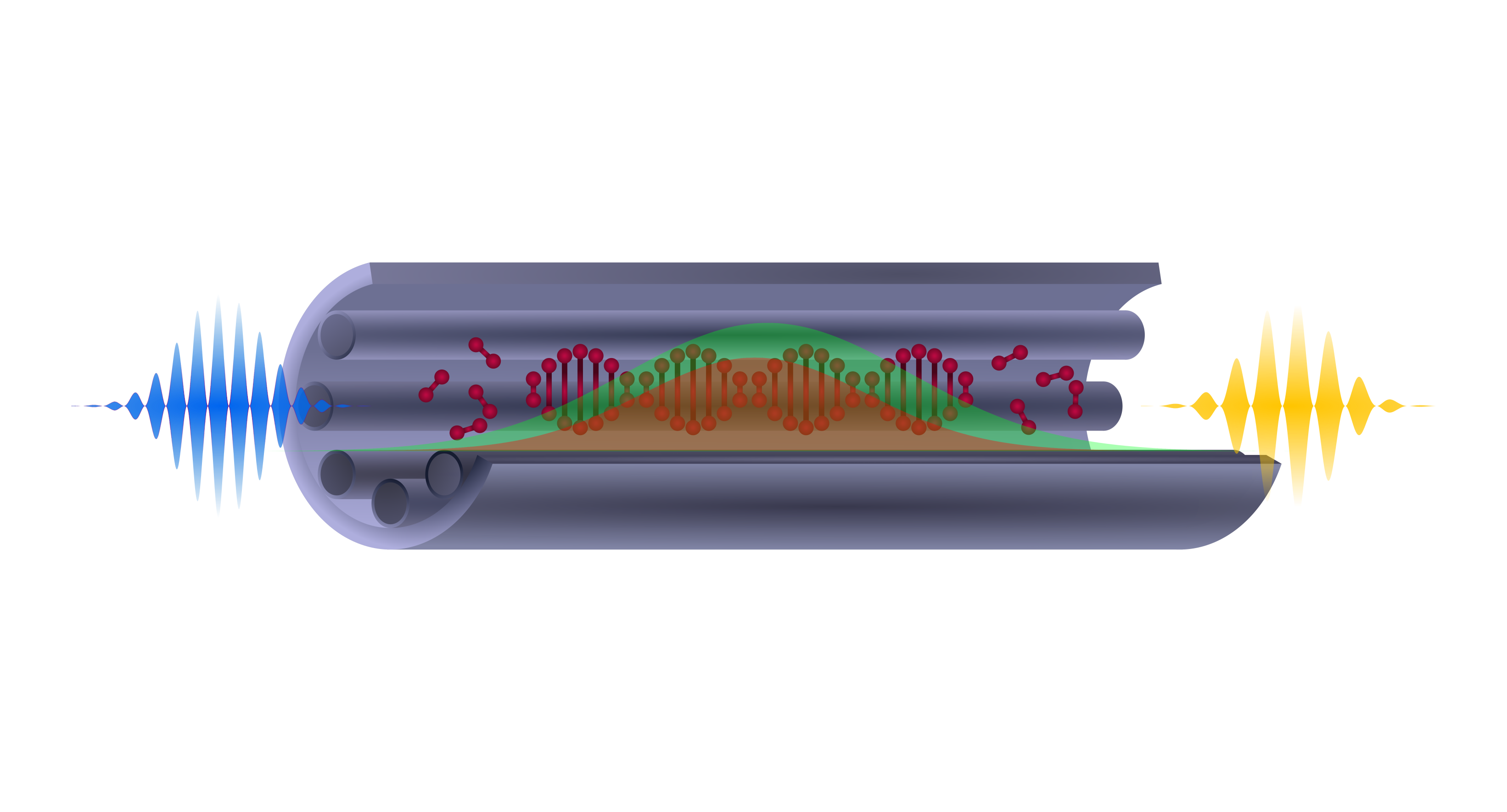}
 \caption{Graphical representation of molecular modulation in a gas-filled ARF, showing the microstructure inside the fibre. Hydrogen molecules are depicted in red and, for visual clarity, they are placed aligned with one another instead of scattered around the hollow core. In the area of the fibre where the pump (green) and Stokes (red) pulses overlap, the molecules vibrate at unison, generating a coherence wave that subsequently faciliates the inelastic scattering of the input mixing pulse (blue), causing its frequency down-conversion (yellow).}
 \label{fig_fibre_frec_con}
\end{figure}

In this work we explore the potential of molecular modulation for the efficient frequency conversion of squeezed vacuum states. In this process, illustrated in Fig. \ref{fig_fibre_frec_con}, a coherence wave of synchronous molecular oscillations is first generated in the hydrogen gas through stimulated Raman scattering (SRS) of intense pump pulses. This optical phonon wave can then be used, within its lifetime, for thresholdless frequency up- or down-conversion of arbitrary light fields \cite{liang2000sideband, weber201217}. By analyzing this process when the input state, referred to hereafter as mixing state, is a squeezed vacuum field with a high expected photon number, we study if and how the reduced quadrature uncertainty can be transferred to the frequency-converted counterpart. The theoretical framework required to describe this complex phenomenology expands previous models \cite{gonzalez2025entanglement, walls1971quantum} to enable analytical treatment of squeezing-based dynamics in gas-filled ARFs. In particular, we find that the transfer of squeezing between the interacting fields can be very efficient depending on both the amplitude of the coherence waves and the squeezing parameter of the input signal. We then derive analytical expressions for the minimum converted-mode variance attainable, revealing that squeezing levels below --40 dB can be achieved under realistic conditions. Our results may have implications in fields such as quantum metrology, strong-field science and sensing, where access to frequency-tailored squeezed vacuum states would be greatly beneficial.

\section{Quantum frequency conversion through molecular modulation in ARFs}
In this section, we will briefly introduce the model used for the frequency conversion process inside ARFs, thoroughly described in \cite{gonzalez2025entanglement}. As mentioned before, we will study quantum frequency conversion through molecular modulation in a hydrogen-filled ARF. This is a two step process, in which first a coherence wave is generated in the molecular ensemble via SRS using a coherent state of light as the pump, and later this coherence wave is used to inelastically scatter an arbitrary mixing state, shifting its frequency. Although there is extensive literature on the semiclassical model of SRS generation of molecular coherence \cite{raymer1990iii}, in order to account for quantum properties of light, we will use the quantum Hamiltonian framework introduced in Ref.~\cite{gonzalez2025entanglement}. This model captures the interaction of linearly-polarized light with the Q(1) vibrational transition of hydrogen, featuring a characteristic Raman frequency \(\Omega\sim 2\pi\times 125\)~THz \cite{dickenson2013fundamental}. Moreover, each of the molecules is effectively treated as a two-level system coupled with two different frequency light modes: the pump mode and the Stokes mode, down-shifted by the Raman frequency with respect to the pump. Although the original formalism in \cite{gonzalez2025entanglement} considers both Stokes and anti-Stokes generation processes, in this work we will neglect the latter as all molecules will be assumed to be in their ground vibrational state, a very good approximation at room temperature. Thus, by considering minimal coupling between the molecules and the quantized electric fields, and neglecting direct interactions between the molecules, we can derive an effective Hamiltonian that captures the second-order process of Raman scattering \cite{gonzalez2025entanglement}
\begin{equation}\label{H}
\begin{split}
    H&= H_s + H_I =\hbar\Omega J_{z}+\hbar\omega_{P}a_{P}^{\dagger}a_{P}+\hbar\omega_{S}a_{S}^{\dagger}a_{S}+\hbar Ge^{i\Delta\beta z}a_Pa_S^{\dagger} J^{+}+\hbar G e^{-i\Delta\beta z}a_{P}^{\dagger}a_{S}J^{-}.
\end{split}
\end{equation}

where \(\omega_{P}\) is the frequency of the pump photons, \(\omega_S=\omega_P-\Omega\) is the frequency of the Stokes photons, and the real-valued coupling constant \(G\), is related to the frequencies of the interacting fields, the quantization volume in the fibers and the individual couplings of the Stokes and pump modes with the hydrogen molecules (see supplementary material of \cite{gonzalez2025entanglement}). 

Here, \( \Delta\beta = \beta_P-\beta_S\) is the difference in propagation constants between the pump and Stokes modes. 
Note that the time considered in this work is related to the propagation distance inside the fiber as \(z\approx ct\), and this relation can be used to map the time intervals considered to the corresponding fiber length.
The operators \(\{a_P, a_P^{\dagger},a_S,a_S^{\dagger}\}\) are bosonic ladder operators acting on the pump and Stokes modes, while \(\{J_z, J^{+}, J^{-}\}\) are collective spin operators acting on the state of the molecular ensemble. These operators appear due to the indistinguishability of the non-interacting molecules, which permits their collective modelling as a global spin of magnitude \(J=N/2\), where \(N\) is the number of molecules inside the fiber. Under the resonance condition \(\omega_S=\omega_P-\Omega\), the interaction term of the Hamiltonian in Eq.~\eqref{H}, \(H_I=\hbar Ge^{i\Delta\beta z}a_Pa_S^{\dagger} J^{+}+\hbar G e^{-i\Delta\beta z}a_{P}^{\dagger}a_{S}J^{-}\) commutes with the self-energy term \(H_s=\hbar\Omega J_{z}+\hbar\omega_{P}a_{P}^{\dagger}a_{P}+\hbar\omega_{S}a_{S}^{\dagger}a_{S}\), meaning that we can split the propagator into the product of the propagators of both terms, where the part associated to \(H_s\) will just add a phase, so our treatment will deal with \(H_I\).
Note that we have also neglected the Stark shift terms of the form \(\hbar\Delta_PJ_za_P^{\dagger}a_P\), \(\hbar\Delta_SJ_za_S^{\dagger}a_S\). Based on the values found in \cite{le1999subfemtosecond}, the constants \(\Delta_{P,S}\) take values of \(\sim 10^{-8}\)~Hz, and in the Holstein-Primakoff approximation, \(J_z\rightarrow -N/2\), with \(N\sim 10^{18}\). Let us define \(H_{\text{Stark}} =\hbar \Delta_PJ_za_P^{\dagger}a_P + \hbar \Delta_SJ_za_S^{\dagger}a_S\). In the low excitation limit, \(\braket{J_z}\approx-N/2\), so we can consider the Stark shift terms to introduce a detuning on \(\omega_P, \omega_S\) respectively of the order of 10~GHz, while the frequencies considered in \cite{gonzalez2025entanglement} are of the order of over 100~THz, so these Stark shift terms can safely be neglected.

This Hamiltonian can be used to model the generation of molecular coherence, where a coherent pump of large mean photon number \(\sim 10^{14}\) experiences a Raman scattering process that generates a synchronous molecular oscillation and the corresponding Stokes field. In the second part of the frequency conversion process, we will consider a second mixing state of light that travels along the fiber simultaneously with the pump pulse. As the mixing state is propagated, it encounters the coherence wave generated by the pump and Stokes pulses, that scatters this mixing pulse, generating a frequency-converted pulse. To describe this phenomenon, we can use a Hamiltonian of the same form as Hamiltonian presented in Eq.~\eqref{H}, where we will relabel \(P\rightarrow M, S\rightarrow C\), where \(M\) labels the mixing frequency and \(C\) the resulting converted frequency, shifted by an amount determined by the vibrational Raman shift \(\Omega\). By selecting appropriate phase matching conditions, an up-conversion or down-conversion process can take place \cite{mridha2019thresholdless, hosseini2017enhanced}, but the treatment presented here can be applied to either process.

\section{Squeezed states as mixing states in molecular modulation}
We will discuss the case where the mixing state is a squeezed vacuum state with a large average photon number. In order to do so, we will use several approximations that will allow us to obtain an analytical description of the process. First of all, under realistic experimental conditions, the number of molecules inside the fiber is around \(N\sim 10^{18}\), and initially we will consider all of them to be in the ground state. Upon using a coherent pump of expected photon number \(\sim 10^{14}\), the number of molecular excitations generated will be much smaller than the total number of molecules since \(a_P^{\dagger}a_P+J_z\) is a conserved quantity of the system. 

Within the undepleted pump approximation, $a_P\to\alpha_P$ and the generation Hamiltonian reduces to the two-mode squeezing form $H\simeq g_P\,(e^{i\Delta\beta z} a_S^{\dagger}b^{\dagger}+ e^{-i\Delta\beta z}a_S b)$, where the bosonic operators $b,\ b^{\dagger}$ come from performing the Holstein-Primakoff\cite{holstein1940field} approximation on the operators $J^{-}, J{+}$, as it will be discussed further down this section. Under these approximations, the Heisenberg solution is $b(t)=b(0)\cosh(g_Pt)-ie^{i\Delta\beta z}\,a_S^{\dagger}(0)\sinh(g_P t)$ with $g_P = G\sqrt{N}\alpha_P$. For molecules initially in the ground state and a Stokes seed modelled as a coherent state $\ket{\alpha_S}_S$ of amplitude \(\alpha_S\) this gives
\begin{equation}\label{eq:genmoments}
    \braket{b}=-i\alpha_S^{*}e^{i\Delta\beta z}\sinh(g_Pt),
    \qquad
    \braket{b^{\dagger}b}=\left(1+|\alpha_S|^{2}\right)\sinh^{2}(g_Pt).
\end{equation}
The reduced state of the molecular mode is a displaced thermal state $\rho_H=D(\alpha_H)\,\rho_{\rm th}(\bar n_{\rm th})\,D^{\dagger}(\alpha_H)$ with $\bar n_{\rm th}=\sinh^{2}(g_Pt)$ and amplitude $\alpha_H\equiv \braket{b}$ from Eq.~\eqref{eq:genmoments}. Following this expression, a non-vanishing coherence amplitude requires$\braket{a_Pa_S^{\dagger}}\neq0$, i.e., photon-number coherence in both fields as to lowest order in the interaction $\braket{b}=-i\,G\sqrt{N}\,t\,e^{i\Delta\beta z}\braket{a_Pa_S^{\dagger}}$, so the molecular coherence is driven by the pump--Stokes beat note at the Raman frequency and inherits its relative phase.
In the state of the molecules, the relative thermal content of the coherence waves is fixed entirely by the seed brightness $n_{\rm seed}=|\alpha_S|^{2}$ as $\bar n_{\rm th}/|\alpha_H|^{2} = n_{\rm seed}^{-1}$. Thus, hereafter we will approximate $\rho_H$ by the pure coherent state $\ket{\alpha_H}_H$ and consider the initial state of the mixing stage to be $\ket{\Psi_0}=S_M(\xi)\ket{0}_M\ket{0}_C\ket{\alpha_H}_H$, where $S_M(\xi)$  is the single-mode squeezing operator applied to the mixing subspace with \(\xi=r e^{i\theta}\), where \(r\) is the squeezing parameter and \(\theta\) the angle of the squeezing ellipse with respect to the quadrature axes. It should be stressed that this is an approximation at the level of the low-order moments that drive the conversion, and not at the level of the state itself. Under these conditions, $\braket{b}$ is reproduced exactly by construction, while $\braket{b^{\dagger}b}=|\alpha_H|^{2}\left(1+1/n_{\rm seed}\right)$ carries a relative error $n_{\rm seed}^{-1}$ that quantifies the level of accuracy for the converted photon number in the coherent-state model. The quadrature variances of the molecular state are more sensitive, since the residual phase uncertainty of the coherence wave $\delta\phi^{2}=(1+2\bar n_{\rm th})/(4|\alpha_H|^{2})$, rotates part of one mode quadrature into another. 

During the mixing-conversion process, we will consider that the expected number of photons in the mixing mode is small compared to the number of excitations in the molecular ensemble, i.e. $\sinh^2 r\ll|\alpha_H|^2\ll N$. Fulfillment of this condition implies that the molecular vibrational excitations are not significantly depleted and, therefore, the coherence is kept unaltered during the molecular modulation process. Furthermore, the transfer of squeezing is governed by the stronger requirement $e^{2r}\ll 2|\alpha_H|$, which limits the anti-squeezed quadrature rotation. In this undepleted regime, it is convenient to use the Holstein-Primakoff formalism \cite{holstein1940field}\ to map the spin ladder operators into bosonic ladder operators \(b, b^{\dagger}\). If the number of molecules in the system is very large (\(N\sim 10^{18}\) in our case), and the system is in the low excitation regime, this mapping reduces to \(J^{+}\rightarrow\sqrt{N}b^{\dagger}\), \(J^-\rightarrow\sqrt{N}b\) at the leading order. Using this transformation and under conditions of perfect phase matching, the interaction Hamiltonian for the mixing process can be written considering \(\hbar=1\) as
\begin{equation}\label{H int HP}
\begin{split}
    H_I^{M}= G\sqrt{N}a_Ma_C^{\dagger} b^{\dagger}e^{i\Delta\beta_{M,C}z}+ G\sqrt{N}a_{M}^{\dagger}a_{C}b e^{-i\Delta\beta_{M,C}z},
\end{split}
\end{equation}
with \(\Delta\beta_{M,C}=\beta_M-\beta_C\), where \(\beta_M\) and \(\beta_C\) are the propagation constants of the mixing and converted modes. Note that, although in this work we will employ the same notation for the coupling constant $G$  in both generation of coherence and conversion processes, they will be in general different owing to their dependence on several parameters of the system such as the frequency (see supplementary material of \cite{gonzalez2025entanglement} for more details). In addition, we will consider that the phase-matching conditions for the conversion are satisfied, with \(|\Delta\beta-\Delta\beta_{M,C}|=0\).

The squeezing operator can not only be regarded as an operator acting on a state, but also as inducing a Bogoliubov transformation on the mixing-mode ladder operators \cite{bishop1986generalised, knight2004squeezed}. Using this property, it is possible to exchange the order of the squeezing operator and the propagator for this Hamiltonian, \(\exp{(-it H_I^{M}})\). This is done by considering the series expansion of the propagator, which is a sum of powers of the Hamiltonian in Eq.~\ref{H int HP}, and introducing the corresponding resolutions of the identity given by the unitary squeezing operator \(\mathbb{1}=S(\xi)S^{\dagger}(\xi)\), that induces the following transformation on \(a_M, a_M^{\dagger}\)\cite{scully1997quantum}:
\begin{align}\label{stransform}
    &S^{\dagger}(\xi)a_MS(\xi)=a_M\cosh{r}-a_M^{\dagger}e^{i\theta}\sinh{r},\\
    &S^{\dagger}(\xi)a_M^{\dagger}S(\xi)=a_M^{\dagger}\cosh{r}-a_Me^{-i\theta}\sinh{r}.
\end{align}
Without loss of generality, we will limit this study to the case \(\theta=\pi\) as choosing a different value for \(\theta\) would only cause a rotation of the quadrature that is being squeezed, without impacting the overall conversion dynamics. Note that the beam-splitter interaction of Eq.~(\ref{H int HP}) carries a $\pi/2$ phase, so that the squeezed quadrature is exchanged during conversion. Hence a mixing field squeezed in the $P$ quadrature produces a converted field squeezed in the $X$ quadrature, which is the convention used in this work.

As a result, by selecting a sufficiently bright squeezed vacuum state such that \(e^{-r}\ll e^{r}\), we can obtain the transformed Hamiltonian \(S_{M}^{\dagger}(\xi)H_I^{M}S_{M}(\xi)=H_0+H_1\), where
\begin{equation}\label{transformed H}
    \begin{split}
        H_0&=G\sqrt{N}\frac{e^r}{2}(a_Me^{i\Delta\beta_{M,C}z}+a_M^{\dagger}e^{-i\Delta\beta_{M,C}z})(a_C^{\dagger}b^{\dagger}+a_Cb),\\
        H_1&=G\sqrt{N}\frac{e^{-r}}{2}(a_Me^{i\Delta\beta_{M,C}z}-a_M^{\dagger}e^{-i\Delta\beta_{M,C}z})(a_C^{\dagger}b^{\dagger}-a_Cb).
    \end{split}
\end{equation}
Interestingly, the mixing quadratures $X_M\propto a_M + a_M^\dagger$ and $P_M\propto a_M - a_M^\dagger$ appear in $H_0$ and $H_1$ rotated by an angle given by $-\Delta\beta_{M,C}z$. This does not affect the dynamics under phase matching, as the spatial phases would vanish when considering $\braket{b}$ in $H_I^{M}$ before the transformation. Therefore, in the following parts of the text we will consider this and discard the exponential factors including either $\Delta\beta$ or $\Delta\beta_{M,C}$, which would be equivalent to setting $\Delta\beta-\Delta\beta_{M,C}=0$ before any calculation with $H_I^{M}$. Additionally, for mathematical simplicity we will consider the coherent Stokes seed amplitude $\alpha_S$ to have a complex phase of $-\pi/2$, with $\alpha_S=|\alpha_S|e^{-i\pi/2}=-i|\alpha_S|$, which would finally render $\alpha_H$ as real-valued under phase matching with $\alpha_H=|\alpha_S|\sinh(g_P t)$.

\subsection{First-order Zassenhaus approximation}
Since both the coupling constant of \(H_0\) and its expectation value for short times are much larger than those of \(H_1\), it is natural to consider \(H_1\) as a perturbation with respect to \(H_0\). On the other hand, the typical timescales of quantum frequency conversion experiments in ARFs are in the nanosecond range, corresponding to effective interaction lengths in the meter scale \cite{tyumenev2022tunable, gonzalez2025entanglement}. Considering this, it is reasonable to perform a Zassenhaus expansion \cite{ casas2012efficient} of the propagator associated to this Hamiltonian, retaining terms of zeroth and first order: 
\begin{equation}\label{Zassenenhaus1}
    \begin{split}
        &\exp(-itH_0-itH_1)\approx\exp(-itH_0)\exp(-itH_1)\exp(t^2[H_0,H_1]/2),
    \end{split}
\end{equation}
\begin{equation}\label{Zassenenhaus_commutator}
    \begin{split}
        \frac{t^2}{2}[H_0,H_1]=&\frac{t^2G^2N}{4}(a_M^2-a_M^{\dagger 2})(1+b^{\dagger}b+a_C^{\dagger}a_C)+\frac{t^2G^2N}{4}(a_C^2b^2-a_C^{\dagger 2}b^{\dagger 2}).
    \end{split}
\end{equation}
The first two factors of the approximate propagator in Eq.~\eqref{Zassenenhaus1} allow us to obtain an exact solution for the Heisenberg equations of operators \(a_M, a_C, b\). For instance, the solution for the Heisenberg equations for\(\ a_C, b\) under \(H_0\) can be written as
\begin{align}
    b^{(0)}(t)&=b(0)\cosh\left(\frac{G\sqrt{N}e^r}{2}(a_M(0)+a_M^{\dagger}(0))t\right)-ia_C^{\dagger}(0)\sinh\left(\frac{G\sqrt{N}e^r}{2}(a_M(0)+a_M^{\dagger}(0))t\right),\nonumber\\
    a_C^{(0)}(t)&=a_C(0)\cosh\left(\frac{G\sqrt{N}e^r}{2}(a_M(0)+a_M^{\dagger}(0))t\right)-ib^{\dagger}(0)\sinh\left(\frac{G\sqrt{N}e^r}{2}(a_M(0)+a_M^{\dagger}(0))t\right),
\end{align}
where the superscript \((0)\) refers to the term \(H_0\). To write this solution, we used the fact that the operator \((a_M(0)+a_M^{\dagger}(0))\) commutes with \(H_0\), and the hyperbolic sines and cosines in this expression should be interpreted as their power series expansions in the operator argument. The effect of the propagator associated to \(H_0\) on \(a_M\) is to generate a time-dependent operator-valued displacement given by \(-iG\sqrt{N}e^{r}/2(a_C^{\dagger}b^{\dagger}+a_Cb)t\). The Heisenberg equations with respect to \(H_1\) can be solved analytically in a similar fashion.

The first-order term in the Zassenhaus expansion is independent of the squeezing parameter \(r\) and, as the exponent depends quadratically on time, its effect is more notable for longer interaction times. However, this term is not easy to handle analytically, specially when molecular coherence has already been generated. An alternative approach is to linearize the mode \(b\), writing the corresponding ladder operators as
\begin{equation}
    \begin{split}
        b\rightarrow \alpha_H + \delta b,\quad b^{\dagger}\rightarrow \alpha_H + \delta b^{\dagger},\quad [\delta b,\delta b^{\dagger}]=\mathbb{1},
    \end{split}
\end{equation}
where we have taken into account that \(\alpha_H\) is real. With this, we will consider that terms quadratic in the new ladder operators introduced, \(\delta b\) and \(\delta b^{\dagger}\), are small fluctuations that we can neglect. Under this consideration, we write the linearized terms of the Hamiltonian as:
\begin{equation}
    \begin{split}
        &H_0^{l}=\frac{G\sqrt{N}e^{r}}{2}(a_{M}+a_{M}^{\dagger})(\alpha_H a_C^{\dagger} + \alpha_H a_C + a_{C}^{\dagger}\delta b^{\dagger}+a_{C}\delta b),\\
        &H_1^{l}=\frac{G\sqrt{N}e^{-r}}{2}(a_{M}-a_{M}^{\dagger})(\alpha_H a_C^{\dagger}-\alpha_H a_C +a_{C}^{\dagger}\delta b^{\dagger} - a_{C}\delta b),
    \end{split}
\end{equation}
\begin{equation}
    \begin{aligned}
        [H_0,H_1]&\approx \frac{G^2 N}{2}\Big((\alpha_H^2 + 1)(a_M^2 - a_M^{\dagger 2})+\alpha_H^2(a_C^{2}-a_C^{\dagger 2})\\
        &\qquad+\alpha_H(a_M^{2}-a_M^{\dagger 2})(\delta b + \delta b^{\dagger})+a_C^{\dagger}a_C(a_M^{2}-a_M^{\dagger 2})+2\alpha_H(a_C^2\delta b - a_C^{\dagger 2}\delta b^{\dagger})\Big).
    \end{aligned}
\end{equation}
In the commutator, we only retain first-order terms in $\delta b, \delta b^{\dagger}$. Under this approximation, a squeezing term of the frequency converted mode appears explicitly in the first-order term of the Zassenhaus expansion, given by \(G^2 N \alpha_H^2/2(a_{C}^2-a_{C}^{\dagger 2})\), showing the potential of this interaction to transfer quadrature squeezing during the frequency conversion process.
Due to the complex structure of this first-order term, and since we are limiting the analysis to exponential terms quadratic in time --higher orders would only be relevant at much longer interaction times beyond the validity range of our formalism--, we will approximate
\begin{multline}
        e^{\Big(\frac{-G^2Nt^2}{2}((a_{M}^2-a_{M}^{\dagger 2})a_{C}^{\dagger}a_{C}+\alpha_H(\delta b^{\dagger}-\delta b) a_{C}^{\dagger}a_{C}+\alpha_H^2(a_{C}^2-a_{C}^{\dagger 2}))\Big)}\approx\\
        e^{\Big(\frac{-G^2Nt^2}{2}(a_{M}^2-a_{M}^{\dagger 2})a_{C}^{\dagger}a_{C} -\frac{G^2 N \alpha_H t^2}{2}(\delta b^{\dagger}-\delta b) a_{C}^{\dagger}a_{C}\Big)}e^{\Big( - \frac{G^2 N \alpha_H^2 t^2}{2}(a_{C}^2-a_{C}^{\dagger 2})\Big).}
\end{multline}
 With this simplification, we can obtain analytical expressions for the variance of the quadratures (see Appendix \ref{Zassenhaus Supplementary} for more details about the calculations):
\begin{equation}\label{zasenhaus_approx_X}
    \begin{split}
        \langle \Delta X^2\rangle\approx \frac{1}{8}\left(\exp(-G^2Nt^2\alpha_H^2)-1\right)+\frac{1}{8}\left(\exp(-G^2Nt^2\alpha_H^2)+1\right)\exp\left(\frac{G^2Ne^{2r}t^2}{2}\right),
    \end{split}
\end{equation}
\begin{equation}\label{zasenhaus_approx_P}
    \begin{split}
        \langle \Delta P^2\rangle\approx \frac{1}{8}\left(\exp(G^2Nt^2\alpha_H^2)-1-4\alpha_H^2\right)+\frac{1}{8}\left(\exp(G^2Nt^2\alpha_H^2)+1+4\alpha_H^2\right)\exp\left(\frac{G^2Ne^{2r}t^2}{2}\right).
    \end{split}
\end{equation}

It is important to remark that, as it will be seen in section \ref{Results}, the validity of this approximation remains only for very short times, and that the truncation of the expansion does not preserve the conserved quantities $a_M^{\dagger}a_M+a_C^{\dagger}a_C$ and $b^{\dagger}b-a_C^{\dagger}a_C$ of $H_I^M$. However, this approach provides a first approximation for the dynamics at very short times and gives an intuition of the terms that can produce squeezing, and can be applied to any initial state, although the main results have been derived from the semiclassical approximation introduced in subsection \ref{Semiclassical_main}, that is in better agreement with the numerical results for the timescales considered.

\subsection{Semiclassical approximation}\label{Semiclassical_main}

A different approach for tackling this problem analytically is to make a semiclassical treatment of the operators corresponding to the molecular excitations, i.e. replacing them by their expected values. This is valid when the mixing state exhibits a low number of excitations so that no significant changes are expected in the state of the molecules upon interaction \cite{gonzalez2025entanglement}. Under these assumptions, the semiclassical interaction Hamiltonian can be cast as
\begin{equation}
    H^{sc}_I=G\sqrt{N}\alpha_H(a_M^{\dagger}a_C+a_Ma_C^{\dagger}),
\end{equation}
which represents a beam splitter-like interaction between the mixing and converted modes. The textbook solution of the Heisenberg equations for the operators \(a_M, a_C\) is given by
\begin{equation}
    \begin{split}
        a_M(t)&=a_M(0)\cos(G\sqrt{N}\alpha_Ht)-ia_C(0)\sin(G\sqrt{N}\alpha_Ht),\\
        a_C(t)&=a_C(0)\cos(G\sqrt{N}\alpha_Ht)-ia_M(0)\sin(G\sqrt{N}\alpha_Ht).
    \end{split}
\end{equation}
Although this beam splitter-like solution already predicts transfer of squeezing from the mixing to the converted signal, we can go one step further by considering that the evolution of the operators is given by the semiclassical solution plus some small perturbation $\delta a_M$, $\delta a_C$, replacing the operators in the Heisenberg equations stemming from Eq.~\eqref{H int HP} with the following expansion:
\begin{equation}\label{expansion semiclassical}
    \begin{split}
        &a_M\rightarrow  \lambda a_M^{sc}+\lambda^3\delta a_M,\\
        &a_C\rightarrow  \lambda a_C^{sc}+\lambda^3\delta a_C,\\
        &b\rightarrow b^{sc}+ \lambda^2\delta b,
    \end{split}
\end{equation}

where \(b^{sc}\) = \(\alpha_H\) and we have taken into account that the intensity of the mixing and converted fields will be significantly lower than the coherence generated in the \(b\) mode. This will in turn allow us to consider the semiclassical solutions of the light fields to be of a higher perturbative order \(\lambda\) (see Appendix \ref{Semiclassical supplementary} for more details on this derivation). With this consideration, the time evolution of the quadrature variances of the converted field is given by
\begin{equation}\label{x_semiclassical_standard}
        \langle\Delta X^2\rangle_{sc+\delta}=\frac{1}{4}\left(1+(e^{-2r}-1)\sin^2(g_Ht)\right)
        +\frac{1}{8}f_1(r)\left(\frac{g_Ht}{4\alpha_H^2}-\frac{1}{8\alpha_H^2}\sin(2g_Ht)\right)\sin(2g_Ht)
\end{equation}
\begin{equation}\label{p_semiclassical_standard}
        \langle\Delta P^2\rangle_{sc+\delta}=\frac{1}{4}\left(1+(e^{2r}-1)\sin^2(g_Ht)\right)
        +\frac{1}{8}f_2(r)\left(\frac{g_Ht}{4\alpha_H^2}-\frac{1}{8\alpha_H^2}\sin(2g_Ht)\right)\sin(2g_Ht)
\end{equation}
with $g_H = G\sqrt{N}\alpha_H$, \(f_1(r)=(4\cosh^2(r)\sinh^2(r)+8\sinh^4(r)-2\sinh(r)\cosh(r)-12\sinh^3(r)\cosh(r))\) and \(f_2(r)=(4\cosh^2(r)\sinh^2(r)+8\sinh^4(r)+2\sinh(r)\cosh(r)+12\sinh^3(r)\cosh(r))\).
Writing the hyperbolic functions in exponential form one finds $f_1(r)=-e^{2r}+\frac52-3e^{-2r}+\frac32e^{-4r}$ and $f_2(r)=\frac32e^{4r}-3e^{2r}+\frac52-e^{-2r}$, so that the $e^{4r}$ contribution cancels identically in $f_1$. The corrections therefore break down at different scales for the two quadratures, namely when $e^{2r}g_Ht/\alpha_H^2\sim1$ for $\langle\Delta X^2\rangle$ and when $e^{4r}g_Ht/\alpha_H^2\sim1$ for $\langle\Delta P^2\rangle$. In both cases, the perturbative term eventually overtakes the leading one, so that the corrections cannot describe the regime in which the molecular coherence is appreciably depleted by the mixing and converted fields. These expressions contain secular terms with a linear factor of \(t\), that are a source of error of this approximation, and although for the magnitude of \(r\) and \(\alpha_H\) as well as time scale considered the secular terms are not a major concern, they  can be eliminated using the Lindstedt-Poincaré method \cite{lindstedt1882wiss, poincare1899methodes} (see Appendix \ref{Semiclassical supplementary}), yielding
\begin{equation}
\begin{aligned}\label{LindstedtPoincare_result_1}
        \braket{\Delta X^2}_{L-P}&\approx \frac{1}{4}\left(1+(e^{-2r}-1)\sin^2(g_H t(1+w_1)\right)\\
        &\qquad-\frac{1}{8\alpha_H^2}\left(-\sinh^2(r)\cosh^2(r)+3\sinh^3(r)\cosh(r)-2\sinh^4(r)\right)\cos(2g_H  t(1+w_1))\sin^2(g_H  t(1+w_1)),
\end{aligned}
\end{equation}
\begin{equation}
\begin{aligned}\label{LindstedtPoincare_result_2}
         \braket{\Delta P^2}_{L-P}&\approx \frac{1}{4}(1+(e^{2r}-1)\sin^2(g_H t(1+w_2))\\
         &\qquad-\frac{1}{8\alpha_H^2}\left(\sinh^2(r)\cosh^2(r)+3\sinh^3(r)\cosh(r)+2\sinh^4(r)\right)\cos(2g_Ht(1+w_2))\sin^2(g_H t(1+w_2)),
\end{aligned}
\end{equation}
where the parameters \(w_1,\ w_2\) are given by
\begin{equation}
    \begin{split}
        w_1&=\frac{1}{4\alpha_H^2}\frac{-\sinh^2(r)\cosh^2(r)+3\sinh^3(r)\cosh(r)-2\sinh^4(r)}{\sinh(r)\cosh(r)-\sinh^2(r)},\\
        w_2&=\frac{1}{4\alpha_H^2}\frac{\sinh^2(r)\cosh^2(r)+3\sinh^3(r)\cosh(r)+2\sinh^4(r)}{\sinh(r)\cosh(r)+\sinh^2(r)},
    \end{split}
\end{equation}
It is worth noting that at the maximum conversion, which corresponds to $g_Ht=\pi/2$, the first-order correction obtained by standard perturbation theory, in Eq.(\ref{x_semiclassical_standard}) and Eq.(\ref{p_semiclassical_standard}) vanishes and we retrieve the original semiclassical result predicting full squeezing transfer. However, this is an artifact of the first-order semiclassical treatment. In Eqs.~\eqref{LindstedtPoincare_result_1}-\eqref{LindstedtPoincare_result_2}, the introduction of the frequency shift proportional to the parameters \(w_{1,2}\) in the quadrature yields a result different from zero at $g_Ht=\pi/2$, allowing us to obtain a bound to the maximum squeezing that can be transferred to the converted state (see Eq.~\eqref{LindstedtPoincare_bound_calc} of the supplementary material for more details):
\begin{equation}\label{floor}
   \min_t\braket{\Delta X^2}\approx\frac{e^{-2r}}{4}+\frac{e^{2r}}{64\alpha_H^2},
\end{equation}
where the second term arises due to the influence of the light modes on the quantum state of the molecules. The two terms compete, so the transfer is optimal for the squeezing parameter $r_{\rm opt}=\tfrac{1}{2}\ln(4\alpha_H)$ that yields
\begin{equation}\label{ropt}
    \min_{r,t}\braket{\Delta X^2}=\frac{1}{8\alpha_H},
\end{equation}
that is, the maximum squeezing that can be transferred is $10\log_{10}\alpha_H$ dB below the vacuum level, and is set by the brightness of the coherence wave alone. In the next section, we will compare the analytical predictions of our model to full numerical solutions of the Heisenberg equations.

\section{Numerical results and discussion}\label{Results}
In order to quantify the validity of the analytical expressions derived in the previous sections, we numerically solve the Heisenberg equations for the expectation values of the operators of interest. To obtain a closed set of equations, we use cumulant expansions \cite{kubo1962generalized} and assume that the joint cumulant of a certain number of operators \(N_c\) $= 0$. This assumption can be used to write the expected value of a product of \(N_c\) operators in terms of a sum of products of expected values of \(n<N_c\) operators. This is implemented in the Julia programming language using the open-source QuantumCumulants.jl package \cite{plankensteiner2022quantumcumulants}. In the expansion, we have kept terms up to third order, providing enough precision to capture the dynamics under the Hamiltonian in the Holstein-Primakoff approximation.

Under this framework, in this section we present numerical and analytical results for the time evolution of the quadratures of frequency-converted mixing modes. For the examples, we have selected two values of the amplitude of the coherence waves excited in the medium, i.e.  $\alpha_H=5\times 10^6,5\times 10^4$, as well as different values of the squeezing parameter of the mixing state $r \in [0,10]$ while fixing $N=1.8\times 10^{18}$, $G=3\times 10^{-8}$ Hz. Note that the specific choice of these parameters is not critical, although they are all reasonable from the experimental point of view. On the other hand, in order to allow comparison between different settings, the temporal evolution of the quadratures will be displayed as a function of the normalized time $\tau_s = g_H t$.
\begin{figure}[h]
\centering
\includegraphics[width=\linewidth]{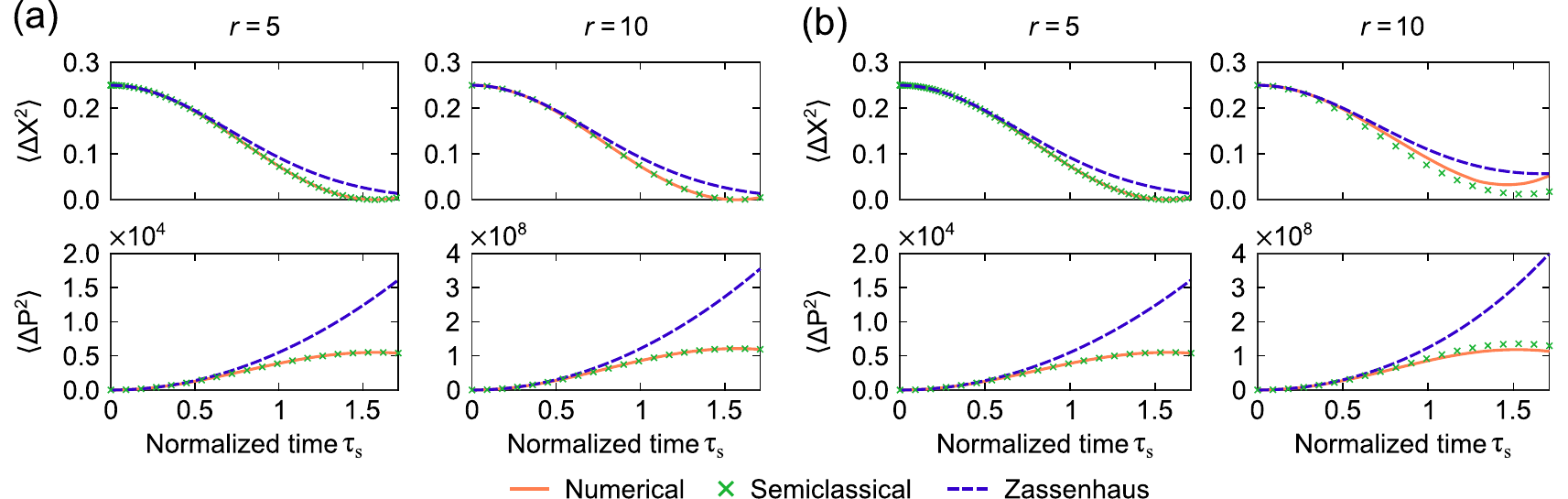}
\caption{Time evolution of the field quadrature variances of the converted mode for initial molecular coherence amplitude $\alpha_H=5\times 10^6$ (a) and $\alpha_H=5\times 10^4$ (b). A squeezed vacuum state with squeezing parameters \(\ r=5, 10\) is used as mixing mode.}
\label{alpha_5e6_5e4}
\end{figure}

In Fig.~\ref{alpha_5e6_5e4} we display the temporal evolution of the \(X\) field quadrature variance of the converted mode for different input squeezing parameters $r$. By fixing \(\alpha_H\), we see that the $\braket{\Delta X^2}$ always decreases over time. Compared to the more precise numerical results (orange-solid lines), the analytical Zassenhaus expression Eq. \eqref{zasenhaus_approx_X} (blue-dashed lines) is able to reproduce this phenomenon at short times, but fails to describe the increase in the variance that occurs after reaching a minimum, which is nonetheless well described by the semiclassical approximation given by Eq. \eqref{LindstedtPoincare_result_1} (cross symbols). For the \(P\) quadrature, while the analytical Zassenhaus expression Eq. \eqref{zasenhaus_approx_P} captures the exponential growth that occurs at short times, it deviates quickly from the numerical prediction, highlighting the need for including higher-order corrections in the model to faithfully reproduce this dynamics. The semiclassical model given by Eqs. \eqref{LindstedtPoincare_result_1}--\eqref{LindstedtPoincare_result_2} is in turn very accurate under all conditions, and only starts deviating from the numerical results for \(\alpha_H = 5\times 10^{4}\) and \(r=10\), conditions at which the mixing signal is intense enough to affect the coherence, thereby rendering our analytical approximations invalid.
\begin{figure}[h]
\centering
\includegraphics[width=\linewidth]{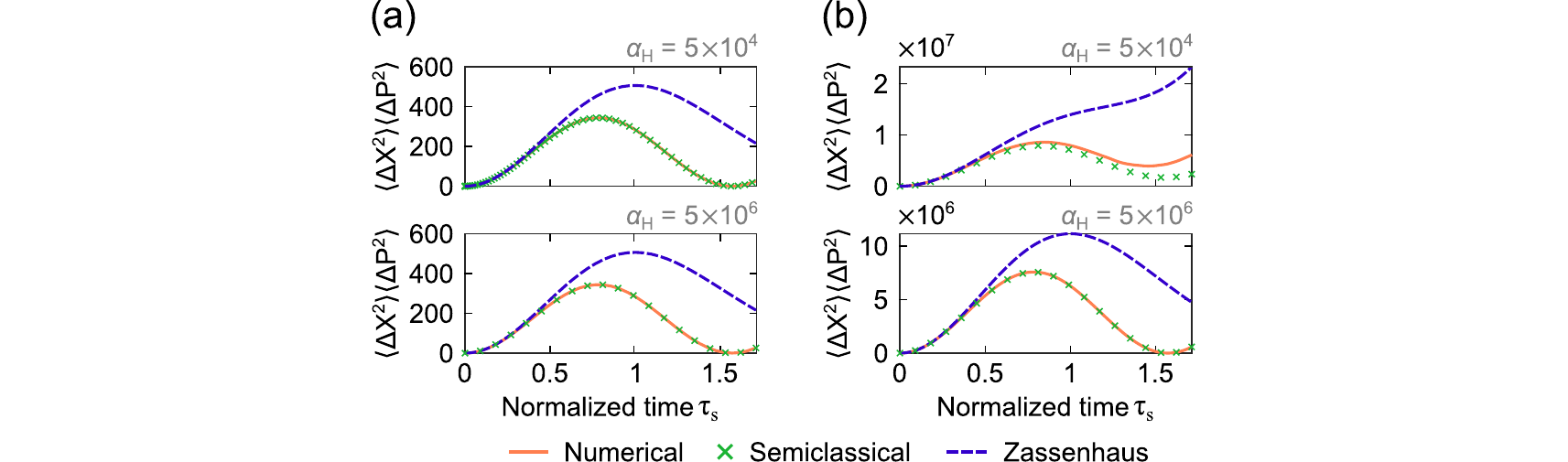} 
\caption{Time evolution of the product of the variances of the field quadrature of the converted mode for initial molecular coherence amplitude \(\alpha_H=5\times 10^6\) and \(\alpha_H=5\times 10^4\). A squeezed vacuum state with squeezing parameters $ r=5$ (a) and $r=10$ (b) is used as mixing mode.}
\label{zas_semi_product_quadratures}
\end{figure}
Fig.~\ref{zas_semi_product_quadratures} shows the evolution of the product of the quadratures for the converted frequency mode, showing how this product also decreases as $\braket{\Delta X^2}$ decreases, following the semiclassical prediction. Thus, we can conclude that, under very general conditions, using molecular coherence generated inside ARFs is a promising approach to transfer squeezing into a frequency-converted mode, and even for a relatively small squeezing parameter, it is possible to obtain a significant decrease in the variance of the \(X\) quadrature below the vacuum level.

\begin{figure}
    \centering
    \includegraphics[width=\linewidth]{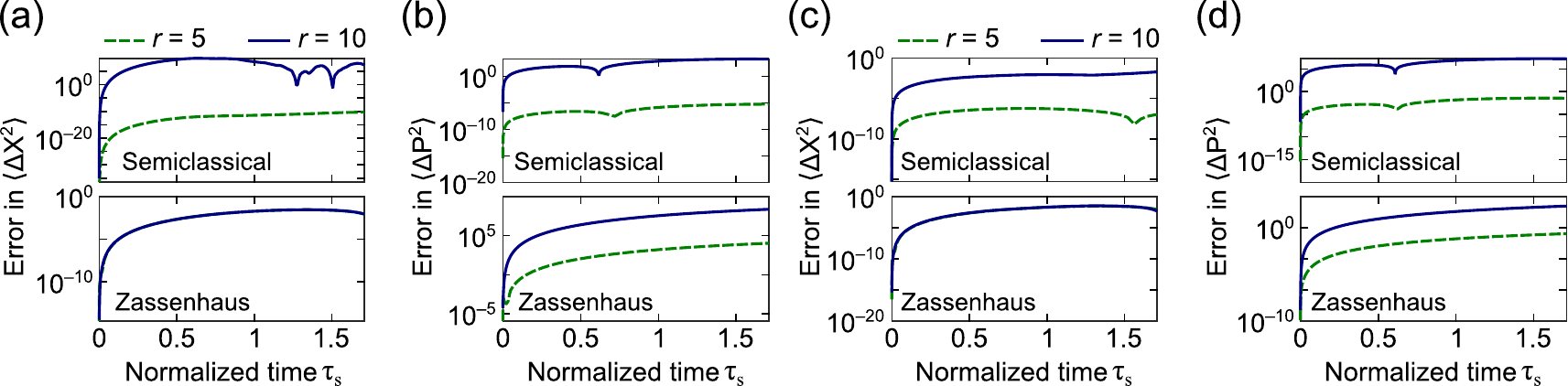}
    \caption{Error of the time evolution of the field quadrature variances of the converted mode obtained by the semiclassical (upper row) and Zassenhaus (bottom row) approximations. The error is calculated as the absolute value of the difference of the analytical and numerical results, considering initial molecular coherence amplitude \(\alpha_H=5\times 10^6\) (panels (a) and (b)) and \(\alpha_H=5\times 10^4\) (panels (c) and (d)). Two different squeezing parameters $r = 5$ (green-dashed line) and $r = 10$ (blue-solid line) are considered for the input state.}
    \label{alpha_5e6_5e4_err}
\end{figure}

\begin{figure}
    \centering
    \includegraphics[width=\linewidth]{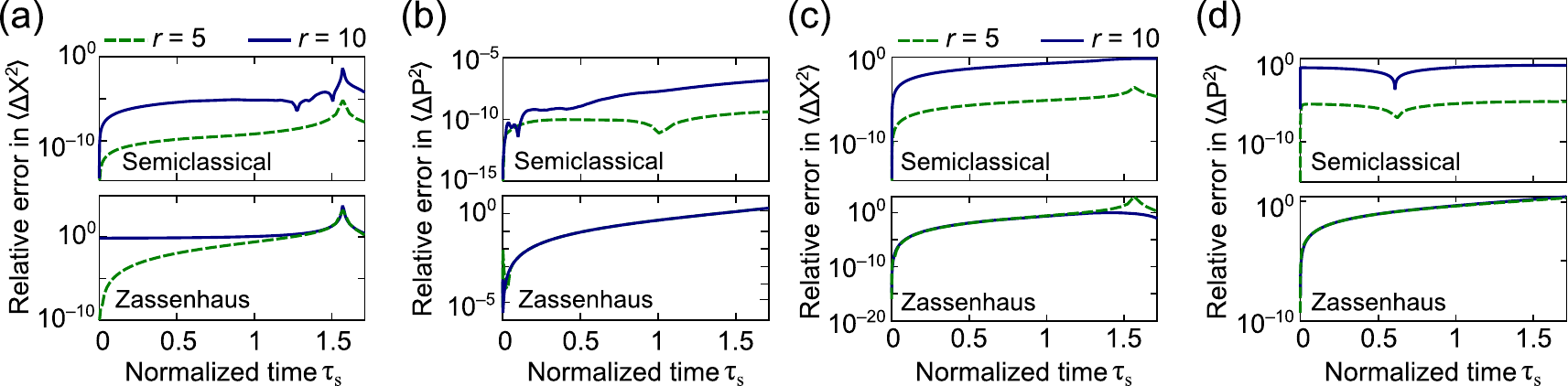}
    \caption{Relative error of the time evolution of the field quadrature variances of the converted mode obtained by the semiclassical (upper row) and Zassenhaus (bottom row) approximations. The error is calculated as the absolute value of the difference of the analytical and numerical results over the value obtained for the latter, considering initial molecular coherence amplitude \(\alpha_H=5\times 10^6\) (panels (a) and (b)) and \(\alpha_H=5\times 10^4\) (panels (c) and (d))). Two different squeezing parameters $r = 5$ (green-dashed line) and $r = 10$ (blue-solid line) are considered for the input state.}
    \label{alpha_5e6_5e4_err_rel}
\end{figure}

The deviations of the analytical predictions with respect to the numerical modelling can be quantified by computing the error of the approximations as the absolute value of the difference between analytical and numerical results. In Fig.~\ref{alpha_5e6_5e4_err} we see that the error of the analytical approximations increases as the mean photon number of the mixing state, set by the squeezing parameter, gets closer to the number of excitations in the coherence wave, as in this case the mixing pulse will have a greater effect on the coherence, as anticipated above. 
For completeness, Fig.~\ref{alpha_5e6_5e4_err_rel} displays the relative error of the analytical approximations with respect to the numerical calculations (i.e, the absolute error displayed in Fig.~\ref{alpha_5e6_5e4_err} weighted by the numerical solutions), which confirms that the semiclassical approximation performs better for $e^{4r}G\sqrt{N}t\ll\alpha_H$, while the Zassenhaus approximation error is comparable for all values of \(r\) considered.

\begin{figure}
\centering
    \includegraphics[width=0.55\linewidth]{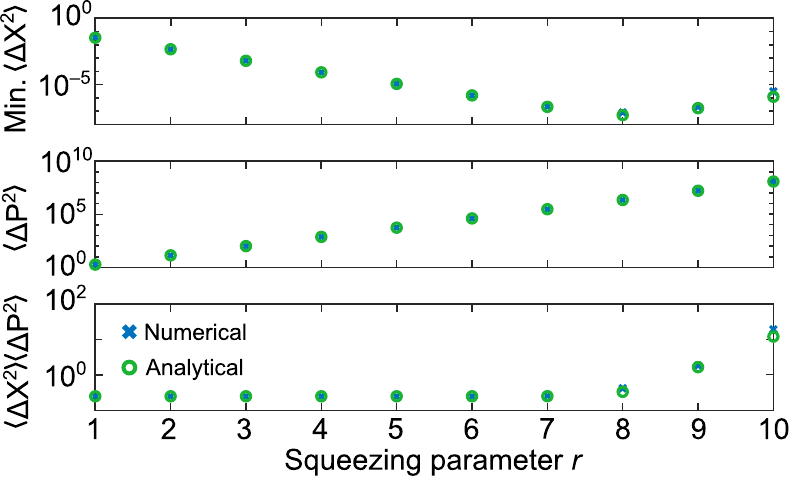}\\
    \caption{Field quadrature variances of the converted mode obtained through Eqs. \eqref{LindstedtPoincare_result_1}--\eqref{LindstedtPoincare_result_2} (cross symbols) and the numerical solutions (empty circles) as function of the squeezing parameter $r$. These results are compared with the values corresponding to the squeezed vacuum state itself, considering initial molecular coherence amplitude \(\alpha_H=5\times 10^6\). The value of the squeezed variances is extracted at the time where $\braket{\Delta X^2}$ reaches its minimum.}
    \label{alpha_5e6_r_variation}
\end{figure}
\begin{figure}
\centering
    \includegraphics[width=0.55\linewidth]{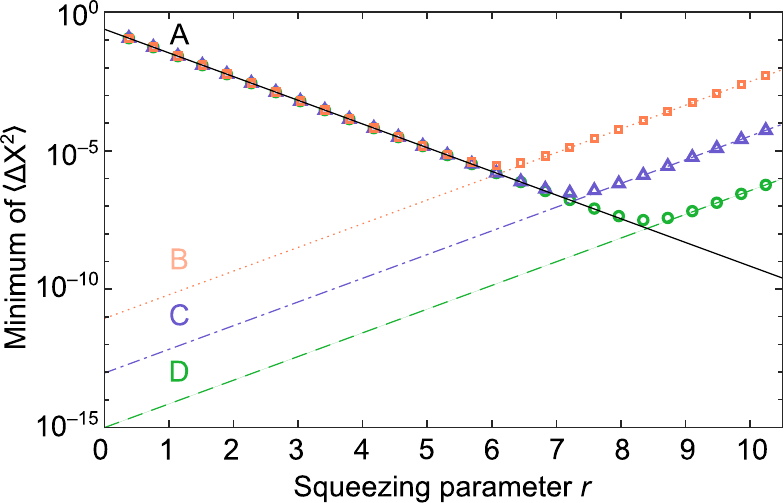}
    \caption{Minimum value of the \(X\) field quadrature variance of the converted mode for different values of the squeezing parameter of the input mixing mode. These results are obtained using Eq. \eqref{floor} for three different values of the molecular coherence $\alpha_H=5\times 10^4$ (squares), $5\times 10^5$ (triangles), $5\times 10^6$ (circles). The analytical results are compared with the values corresponding to the squeezed vacuum state itself \(e^{-2r}/4\) (line A), and the upper bounds \(e^{2r}/64\alpha_H^2\) with $\alpha_H=5\times 10^4$ (line B), $5\times 10^5$ (line C), $5\times 10^6$ (line D).}
    \label{min_comparison}
\end{figure}

In order to investigate the performance limits of the molecular modulation approach, we represent in Fig.~\ref{alpha_5e6_r_variation} the minimum value reached by $\braket{\Delta X^2}$ and the corresponding value of the $\braket{\Delta P^2}$ for different squeezing parameters. Our results reveal that increasing the squeezing parameter of the mixing mode allows the converted state to reach a lower variance. However, it is worth noting that the squeezing transfer degrades as \(r\) grows beyond the value $r_{opt}$ that provides maximum squeezing, which is expected as in this regime the ideal beam splitter-like behaviour is lost. For $\alpha_H=5\times 10^6$, we obtain $r_{\rm opt}\simeq8.1$ and a floor of $5\times 10^{-8}$ according to Eq. \eqref{ropt}, in agreement with the numerical results displayed in Fig.~\ref{alpha_5e6_r_variation} (cross symbols), which follow $e^{-2r}/4$ up to $r\simeq8$ and depart from it for $r=9,\,10$. In Fig.~\ref{min_comparison}, we observe this effect for different values of \(\alpha_H\), highlighting the need for generating sufficient coherence amplitude in order to be able to transfer a large amount of squeezing.

\section{Conclusions}
We have studied theoretically the inelastic scattering with molecular coherence waves generated via SRS in gas-filled ARFs as an approach to transfer squeezing from a mixing light mode in a squeezed-vacuum state to a frequency-converted state. Unlike semiclassical models for SRS \cite{raymer1990iii}, the extension of the full quantum framework introduced in Ref.~\cite{gonzalez2025entanglement}, along with suitable approximations, allows us to study the dynamics of quantum states subject to fiber-based molecular modulation. In order to obtain analytical results, we used a first-order Zassenhaus expansion of the time-evolution propagator, which is applicable for any initial state of the molecules, and is able to qualitatively describe the transfer of squeezing at short timescales. Given that the molecular ensemble is initially in a state with large mean excitation number relative to the mean photon number of the mixing state, we also introduced a semiclassical approximation of the problem where the Hamiltonian reduces to a beam splitter-like operator weighted by the molecular coherence amplitude, plus perturbative corrections to the corresponding solutions of the Heisenberg equations. The analytical predictions agree with numerical modelling using cumulant expansions whenever the number of molecular excitations is significantly larger than the photon numbers of the light modes, as in that case the mixing and converted states leave the state of the molecules largely unaltered. The numerical and analytical results demonstrate that gas-filled ARFs are promising vehicles for the manipulation of squeezed light. For instance, for a squeezed-vacuum mixing state of \(r=5\) and \(\braket{\Delta X^2}\approx10^{-5}\), we have obtained a degree of squeezing of \(-43.4 \text{ dB}\) for the frequency-converted mode using a coherence amplitude of \(\alpha_H = 5\times 10^{6}\). This upper limit to the squeezing transfer would only require propagation through a 2.3-m length of the H$_2$-filled ARF discussed in Ref. \cite{gonzalez2025entanglement}, parameters that are experimentally well within reach.

 We note that optical loss or molecular dephasing have not been included in the current model, so the results must be treated as an upper bound. When considering a possible experimental implementation of this technique, it is worth mentioning that whenever the frequencies involved in the process are within the ultralow-loss transmission bands of the ARF, the attenuation of the interacting photonic modes can be disregarded for the fiber lengths required \cite{petrovich2025broadband}. In this scenario, the main loss source would correspond to the decay of the molecular coherence over dephasing times $T_2$ ranging from hundreds of picoseconds up to 1 nanosecond depending on the gas pressure. In this regard, however, it is important to note that in a temporal reference frame co-moving with the pump and Stokes pulses generating the molecular coherence, new coherence will be found over a longer time scale, since, in the transient SRS regime \cite{chen2024unified}, the amplitude of the coherence wave at a given relative time coordinate is the result of the integrated effects induced by these pulses at previous times \cite{raymer1990iii}, thereby diminishing the influence of \(T_2\). From the theoretical point of view, the inclusion of the effect of molecular dephasing is not straightforward and lies beyond the scope of the present work. One possible route to tackle this problem in the future could be treating the fiber-based arrangement as an open quantum system, enabling an extension of the model using a Lindblad-type formalism \cite{Campaioli2024}.
 Finally, although we have considered that the interacting fields are monochromatic, this approximation is very accurate when narrowband pump pulses are used to generate the molecular coherence \cite{tyumenev2022tunable}. For the particular case of squeezed states, there are techniques allowing for the selection of narrowband components of bright squeezed-vacuum states generated by parametric down-conversion \cite{lemieux2016engineering}.
 
Our results may find applications in modern quantum technologies requiring frequency-tailored quantum states, given the key role of squeezed light in many fields and the potential of ARFs to revolutionize quantum optics.

\bibliography{references-2}

\newpage
\appendix
\section{Numerical treatment: error of cumulant expansion truncation}
The numerical treatment presented in section \ref{Results} is based on numerically solving a set of numerical equations  obtained through taking expectation values of the Heisenberg equations of the operators of interest and performing a cumulant \cite{kubo1962generalized} expansion order three in order to obtain a closed set of equations. Comparing the results to higher orders, orders 4 and 5,  for the expected values of the converted state operators \(a_C, a_C^{\dagger}, a_Ca_C, a_C^{\dagger}a_C, a_C^{\dagger}a_C^{\dagger}\), the change in the results observed is merely quantitative and not justifying going to higher orders . 

\begin{Figure}
\centering
 \includegraphics[width=0.55\linewidth]{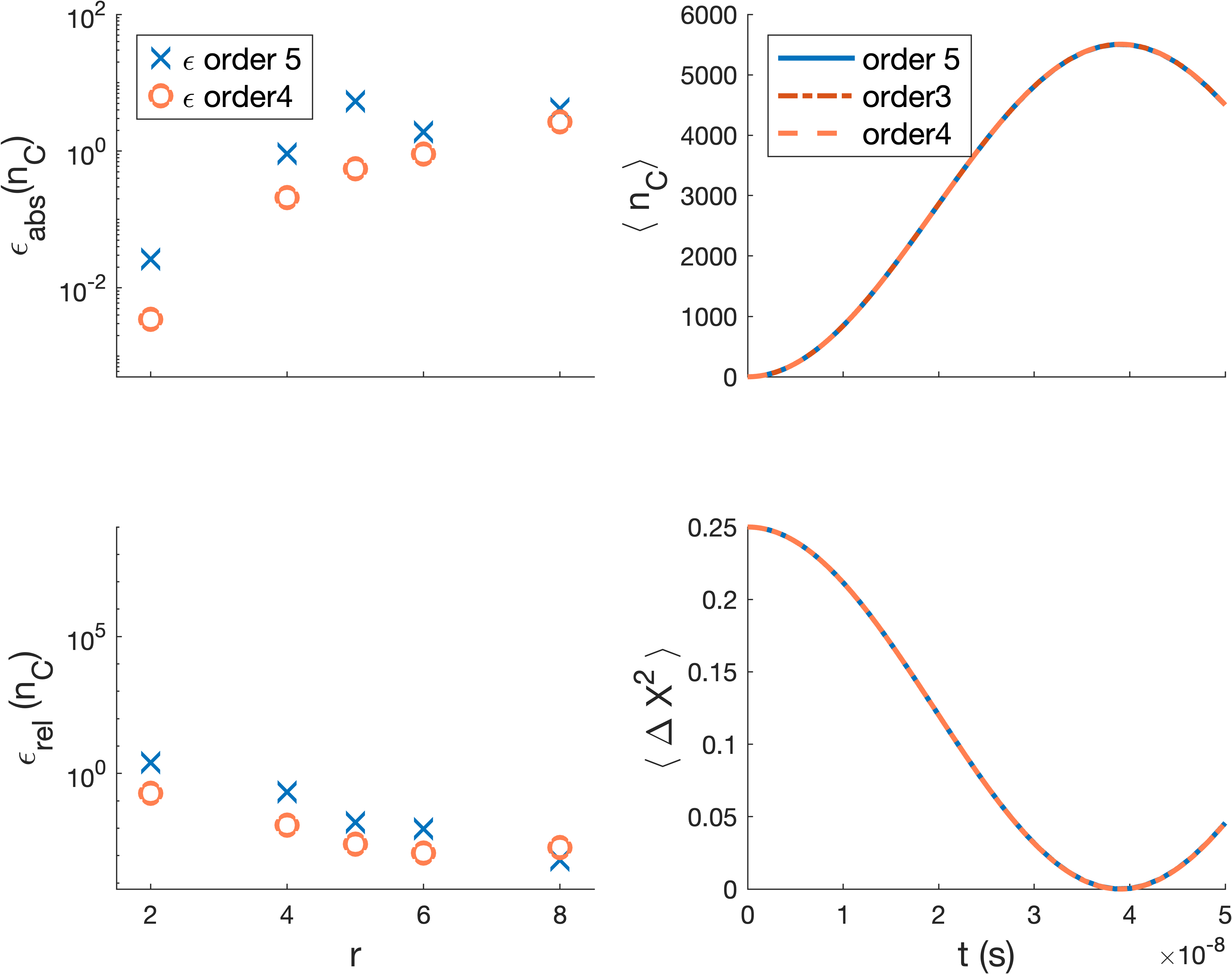}
 \captionof{figure}{Absolute (top left) and relative (bottom left) error for the numerical simulations considering cumulant expansions to order 3 with respect to order 4 and order 5 for different values of r. Cumulant expansion numerical results for the number of converted photons (top right) and the \(X\) quadrature variance (bottom right) for \(r=5\). The parameters considered are \(N=1.8\times 10^{18},\ G=3\times10^{-8} \text{ Hz},\ \alpha_H=10^{6}\). Time is given in seconds.}
 \label{fig_order3_vs_order_5}
\end{Figure}

\begin{Figure}
\centering
 \includegraphics[width=0.65\linewidth]{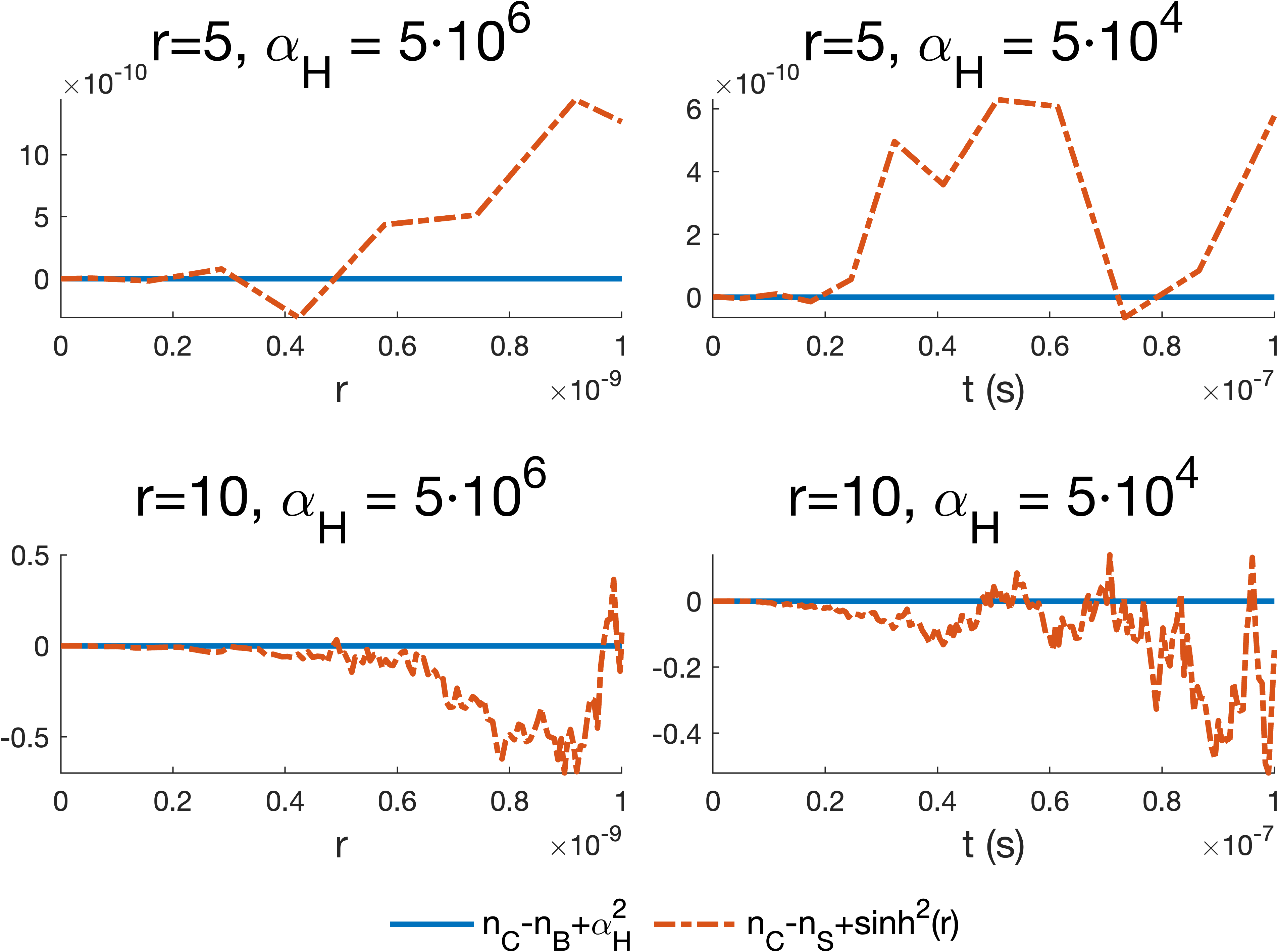}
 \captionof{figure}{Time evolution of the conserved quantities \(\braket{a_C^{\dagger}a_C-b^{\dagger}b +\alpha_H^2}\) and \(\braket{a_C^{\dagger}a_C+a_M^{\dagger}a_M +\sinh^2(r)}\) for  \(r=5,\ r=10\) and \(\alpha_H=5\times 10^{4},\ \alpha_H=5\times 10^{6}\). The parameters considered are \(N=1.8\times 10^{18},\ G=3\times 10^{-8}\) Hz. Time is given in seconds. }
 \label{fig_conserved}
\end{Figure}

In Fig.~\ref{fig_order3_vs_order_5}, one can see how increasing the order of the cumulant expansion does not significantly affect the results obtained, and increasing from \(3\) to \(5\) instead of from \(3\) to \(4\) only marginally changes the result obtained, and as \(r\) increases, the change becomes less relevant. In the left side of Fig.~\ref{fig_order3_vs_order_5}, one can see that the relative error, taken as the relative maximum difference between the results obtained for \(\braket{n_C}\) the different orders of the cumulant expansions, decreases as the value of \(r\) increases. The left panels show comparison between different values of \(r\), while for the right panels, $r=5$ is fixed. Absolute error does increase as \(r\) increases, and for the values of total time and squeezing parameters studied, the relative error obtained by decreasing the order of the cumulant expansion is sufficiently small as to justify using the third order expansion. In Fig.~\ref{fig_conserved}, one can see how the conserved quantities \(\braket{a_C^{\dagger}a_C-b^{\dagger}b +\alpha_H^2}\) and \(\braket{a_C^{\dagger}a_C+a_M^{\dagger}a_M +\sinh^2(r)}\) drift from zero in the numerical simulations. While  \(\braket{a_C^{\dagger}a_C-b^{\dagger}b +\alpha_H^2}\) remains zero within the computer memory, \(\braket{a_C^{\dagger}a_C+a_M^{\dagger}a_M +\sinh^2(r)}\) has an error of \(\sim 4\times 10^{-10}\) for \(r=5\) for the time range considered, while for the case of \(r=10\) this value increases to \(0.5\).

\section{Derivation of the expected values under the first order Zassenhaus approximation}\label{Zassenhaus Supplementary}
This section contains some of the details of the calculations for the expected values of the operators considered using the first order Zassenhaus approximation under the approximation of linearizing the \(b\) mode. We remark here again that this approximation is only valid for short times and that the truncation performed does not conserved the symmetries of the Hamiltonian, although it provides intuition for the dynamics at short times. Using the expansion in Eq.~\eqref{transformed H}, the commutator \([H_0, H_1]\), neglecting the terms above first order in \(\delta b,\ \delta b^{\dagger}\), as these are considered small fluctuations over the coherence amplitude, \(\braket{\delta b}/\alpha_H\ll 1\), we obtain
\begin{equation}
    \begin{split}
        [H_0,H_1]\approx \frac{G^2 N}{2}\Big((\alpha_H^2 + 1)(a_M^2 - a_M^{\dagger 2})+\alpha_H^2(a_C^{2}-a_C^{\dagger 2})+\alpha_H(a_M^{2}-a_M^{\dagger 2})(\delta b + \delta b^{\dagger})+a_C^{\dagger}a_C(a_M^{2}-a_M^{\dagger 2})\\+2\alpha_H(a_C^2\delta b - a_C^{\dagger 2}\delta b^{\dagger})\Big)
    \end{split}
\end{equation}
In this expression, the term \(G^2N/2((a_M^2-a_M^{\dagger 2})\delta b^{\dagger}\delta b+a_C^2\delta b^2 -a_C^{\dagger 2}\delta b^{\dagger 2})\) has been neglected, as it is second order in the fluctuations over \(\alpha_H\), and such fluctuations are small with respect to \(\alpha_H\) in the no coherence depletion hypothesis we are applying, and its influence in the final state will be negligible, as \(\braket{a_M^{2}-a_M^{\dagger\ 2}}=0\) initially. We will further approximate the exponential \(\exp(t^2/2[H_0,H_1])\) as follows
\begin{equation}
    \begin{split}
        &\exp(t^2/2[H_0,H_1])\approx\exp(\frac{G^2 Nt^2}{4}(\alpha_H^2 + 1)(a_M^2 - a_M^{\dagger 2}))\cdot\\&\exp(\frac{G^2 N t^2}{4}\Big(\alpha_H^2(a_C^{2}-a_C^{\dagger 2})+\alpha_H(a_M^{2}-a_M^{\dagger 2})(\delta b + \delta b^{\dagger})+a_C^{\dagger}a_C(a_M^{2}-a_M^{\dagger 2})+2\alpha_H(a_C^2\delta b - a_C^{\dagger 2}\delta b^{\dagger})\Big))\\&\approx\exp(\frac{G^2 Nt^2}{
        4}(\alpha_H^2 + 1)(a_M^2 - a_M^{\dagger 2}))\cdot\\&\exp(\frac{G^2 Nt^2}{
        4}\Big(\alpha_H(a_M^{2}-a_M^{\dagger 2})(\delta b + \delta b^{\dagger})+a_C^{\dagger}a_C(a_M^{2}-a_M^{\dagger 2})+2\alpha_H(a_C^2\delta b - a_C^{\dagger 2}\delta b^{\dagger})\Big))\cdot\\&\exp(\frac{G^2 N t^2}{4}\Big(\alpha_H^2(a_C^{2}-a_C^{\dagger 2})\Big))
    \end{split}
\end{equation}
In this expression, we have neglected the exponential $\exp(-\frac{G^4N^2t^4}{32}[A_1,A_2])$, where \(A_1=\alpha_H(a_M^{2}-a_M^{\dagger 2})(\delta b + \delta b^{\dagger})+a_C^{\dagger}a_C(a_M^{2}-a_M^{\dagger 2})+2\alpha_H(a_C^2\delta b - a_C^{\dagger 2}\delta b^{\dagger})\) and \(A_2=\alpha_H^2(a_C^{2}-a_C^{\dagger 2})\), which is consistent with neglecting terms of order above \(G^2Nt^2\). 
In order to obtain the evolution of operators \(o_C\) acting on the converted state of light, we will compute 
\begin{equation}
    \begin{split}
        \exp(\frac{-t^2}{2}[H_0,H_1])\exp(itH_1)\exp(itH_0)o_C\exp(-itH_0)\exp(-itH_1)\exp(\frac{t^2}{2}[H_0,H_1])
    \end{split}
\end{equation}
First, we will compute the order zero terms, 
\begin{equation}
    \begin{split}
        o_C^{0}=\exp(itH_1)\exp(itH_0)o_C\exp(-itH_0)\exp(-itH_1),
    \end{split}
\end{equation}
and in order to do so, we will use the auxiliary results \(o_C^{(H_0)}=\exp(itH_0)o_C\exp(-itH_0)\), and \(o_C^{(H_1)}=\exp(itH_1)o_C\exp(-itH_1)\), where \(b,\ b^{\dagger}\) will later be taken to be \(\alpha_H+\delta b,\ \alpha_H + \delta b^{\dagger}\) respectively
\begin{align}
     b^{(H_0)}(t)&= b(0)\cosh(\frac{G\sqrt{N}e^r}{2}(a_M(0)+a_M^{\dagger}(0))t)-ia_C^{\dagger}(0)\sinh(\frac{G\sqrt{N}e^r}{2}(a_M(0)+a_M^{\dagger}(0))t),\nonumber\\
    a_C^{\dagger(H_0)}(t)&=a_C^{\dagger}(0)\cosh(\frac{G\sqrt{N}e^r}{2}(a_M(0)+a_M^{\dagger}(0))t)+i b(0)\sinh(\frac{G\sqrt{N}e^r}{2}(a_M(0)+a_M^{\dagger}(0))t),
\end{align}

\begin{equation}
    \begin{split}
    (a_C^{\dagger}a_C)^{(H_0)}(t)=+\frac{1}{2}(a_C^{\dagger}a_C(0)-b^{\dagger}b(0) -1)\\+\frac{1}{2}(a_C^{\dagger}a_C(0)+b^{\dagger}b(0) + 1)\cdot\cosh(G\sqrt{N}e^{r}t(a_M+a_M^{\dagger}))\\ +\frac{i}{2}(a_Cb(0) - a_C^{\dagger}b^{\dagger}(0))\cdot\sinh(G\sqrt{N}e^{r}t(a_M+a_M^{\dagger})),
\end{split}
\end{equation}

\begin{equation}
    \begin{split}
        (a_C^{\dagger}a_C^{\dagger})^{(H_0)}(t)=+\frac{1}{2}(a_C^{\dagger}a_C^{\dagger}(0)+bb(0) )\\+(a_C^{\dagger}a_C^{\dagger}(0)-bb(0) )\cdot\frac{1}{2}\cosh(G\sqrt{N}e^{r}t(a_M+a_M^{\dagger}))\\ +i(a_C^{\dagger}b(0))\sinh(G\sqrt{N}e^{r}t(a_M+a_M^{\dagger})),
    \end{split}
\end{equation}

\begin{equation}
    \begin{split}
        (a_Ca_C)^{(H_0)}(t)=+\frac{1}{2}(a_Ca_C+b^{\dagger}b^{\dagger} )\\+(a_Ca_C(0)-b^{\dagger}b^{\dagger}(0) )\cdot\frac{1}{2}\cosh(G\sqrt{N}e^{r}t(a_M+a_M^{\dagger}))\\ -i(a_Cb^{\dagger}(0))\sinh(G\sqrt{N}e^{r}t(a_M+a_M^{\dagger})),
    \end{split}
\end{equation}

\begin{equation}
    \begin{split}
        &(2a_C^{\dagger}a_C+a_C^{\dagger}a_C^{\dagger}+a_Ca_C)^{(H_0)}(t)=\\
        &\frac{1}{2}(2a_C^{\dagger}a_C (0) - 2b^{\dagger}b(0) -2 + a_C^{\dagger}a_C^{\dagger}(0)+a_Ca_C(0)+b^{\dagger}b^{\dagger}(0)+bb(0))\\
        &+\frac{1}{2}(2a_C^{\dagger}a_C(0)+2b^{\dagger}b(0)+2+a_Ca_C(0)-b^{\dagger}b^{\dagger}(0)+a_C^{\dagger}a_C^{\dagger}(0)-bb(0))\cosh(G\sqrt{N}e^{r}t(a_M+a_M^{\dagger}))\\
        &+\frac{i}{2}(2a_Cb(0)-2a_C^{\dagger}b^{\dagger}(0)+a_C^{\dagger}b(0)-a_Cb^{\dagger}(0))\sinh(G\sqrt{N}e^{r}t(a_M+a_M^{\dagger}))
    \end{split}
\end{equation}

\begin{equation}
    \begin{split}
        &(2a_C^{\dagger}a_C-a_C^{\dagger}a_C^{\dagger}-a_Ca_C)^{(H_0)}(t)=\\
        &\frac{1}{2}(2a_C^{\dagger}a_C (0) - 2b^{\dagger}b(0) -2 - a_C^{\dagger}a_C^{\dagger}(0)-a_Ca_C(0)-b^{\dagger}b^{\dagger}(0)-bb(0))\\
        &+\frac{1}{2}(2a_C^{\dagger}a_C(0)+2b^{\dagger}b(0)+2-a_Ca_C(0)+b^{\dagger}b^{\dagger}(0)-a_C^{\dagger}a_C^{\dagger}(0)+bb(0))\cosh(G\sqrt{N}e^{r}t(a_M+a_M^{\dagger}))\\
        &+\frac{i}{2}(2a_Cb(0)-2a_C^{\dagger}b^{\dagger}(0)-a_C^{\dagger}b(0)+a_Cb^{\dagger}(0))\sinh(G\sqrt{N}e^{r}t(a_M+a_M^{\dagger}))
    \end{split}
\end{equation}

\begin{align}
    b^{(H_1)}(t)&=b(0)\cos(\frac{G\sqrt{N}e^{-r}}{2}(a_M(0)-a_M^{\dagger}(0))t)-ia_C^{\dagger}(0)\sin(\frac{G\sqrt{N}e^{-r}}{2}(a_M(0)-a_M^{\dagger}(0))t),\nonumber\\
    b^{\dagger (H_1)}(t)&=b^{\dagger}(0)\cos(\frac{G\sqrt{N}e^{-r}}{2}(a_M(0)-a_M^{\dagger}(0))t)-ia_C(0)\sin(\frac{G\sqrt{N}e^{-r}}{2}(a_M(0)-a_M^{\dagger}(0))t),\nonumber\\
    a_C^{(H_1)}(t)&=a_C(0)\cos(\frac{G\sqrt{N}e^{-r}}{2}(a_M(0)-a_M^{\dagger}(0))t)-ib^{\dagger}(0)\sin(\frac{G\sqrt{N}e^{-r}}{2}(a_M(0)-a_M^{\dagger}(0))t)\nonumber\\
    a_C^{\dagger(H_1)}(t)&=a_C^{\dagger}(0)\cos(\frac{G\sqrt{N}e^{-r}}{2}(a_M(0)-a_M^{\dagger}(0))t)-ib(0)\sin(\frac{G\sqrt{N}e^{-r}}{2}(a_M(0)-a_M^{\dagger}(0))t)
\end{align}

\begin{equation}
    \begin{split}
    (a_C^{\dagger}a_C)^{(H_1)}(t)=+\frac{1}{2}(a_C^{\dagger}a_C(0)-b^{\dagger}b(0) -1)\\+\frac{1}{2}(a_C^{\dagger}a_C(0)+b^{\dagger}b(0) + 1)\cdot\cos(G\sqrt{N}e^{-r}t(a_M-a_M^{\dagger}))\\ -\frac{i}{2}(a_Cb(0) + a_C^{\dagger}b^{\dagger}(0))\cdot\sin(G\sqrt{N}e^{-r}t(a_M-a_M^{\dagger})),
\end{split}
\end{equation}

\begin{equation}
    \begin{split}
    (a_Ca_C)^{(H_1)}(t)=+\frac{1}{2}(a_Ca_C(0)-b^{\dagger}b^{\dagger}(0))\\+\frac{1}{2}(a_Ca_C(0)+b^{\dagger}b^{\dagger}(0))\cdot\cos(G\sqrt{N}e^{-r}t(a_M-a_M^{\dagger}))\\ -ia_Cb^{\dagger}(0)\cdot\sin(G\sqrt{N}e^{-r}t(a_M-a_M^{\dagger})),
\end{split}
\end{equation}

\begin{equation}
    \begin{split}
    (a_C^{\dagger}a_C^{\dagger})^{(H_1)}(t)=+\frac{1}{2}(a_C^{\dagger}a_C^{\dagger}(0)-bb(0))\\+\frac{1}{2}(a_C^{\dagger}a_C^{\dagger}(0)+bb(0))\cdot\cos(G\sqrt{N}e^{-r}t(a_M-a_M^{\dagger}))\\ -ia_C^{\dagger}b(0)\cdot\sin(G\sqrt{N}e^{-r}t(a_M-a_M^{\dagger})),
\end{split}
\end{equation}

\begin{equation}
    \begin{split}
    (b^{\dagger}b)^{(H_1)}(t)=+\frac{1}{2}(b^{\dagger}b(0)-a_C^{\dagger}a_C(0) -1)\\+\frac{1}{2}(b^{\dagger}b(0)+a_C^{\dagger}a_C(0) + 1)\cdot\cos(G\sqrt{N}e^{-r}t(a_M-a_M^{\dagger}))\\ -\frac{i}{2}(a_Cb(0) + a_C^{\dagger}b^{\dagger}(0))\cdot\sin(G\sqrt{N}e^{-r}t(a_M-a_M^{\dagger})),
\end{split}
\end{equation}

\begin{equation}
    \begin{split}
    (bb)^{(H_1)}(t)=+\frac{1}{2}(bb(0)-a_C^{\dagger}a_C^{\dagger}(0))\\+\frac{1}{2}(bb+a_C^{\dagger}a_C^{\dagger}(0))\cdot\cos(G\sqrt{N}e^{-r}t(a_M-a_M^{\dagger}))\\ -iba_C^{\dagger}(0)\cdot\sin(G\sqrt{N}e^{-r}t(a_M-a_M^{\dagger})),
\end{split}
\end{equation}

\begin{equation}
    \begin{split}
    (b^{\dagger}b^{\dagger})^{(H_1)}(t)=+\frac{1}{2}(b^{\dagger}b^{\dagger}(0)-a_Ca_C(0))\\+\frac{1}{2}(b^{\dagger}b^{\dagger}+a_Ca_C(0))\cdot\cos(G\sqrt{N}e^{-r}t(a_M-a_M^{\dagger}))\\ -ib^{\dagger}a_C(0)\cdot\sin(G\sqrt{N}e^{-r}t(a_M-a_M^{\dagger})),
\end{split}
\end{equation}

\begin{equation}
    \begin{split}
    (a_C^{\dagger}b)^{(H_1)}(t)=\\+(a_C^{\dagger}b(0))\cdot\cos(G\sqrt{N}e^{-r}t(a_M-a_M^{\dagger}))\\ -\frac{i}{2}(a_C^{\dagger}a_C^{\dagger}(0)+bb(0))\cdot\sin(G\sqrt{N}e^{-r}t(a_M-a_M^{\dagger})),
\end{split}
\end{equation}

\begin{equation}
    \begin{split}
    (a_Cb)^{(H_1)}(t)=+\frac{1}{2}(ba_C(0)-a_C^{\dagger}b^{\dagger}(0))\\+\frac{1}{2}(ba_C(0)+a_C^{\dagger}b^{\dagger}(0))\cdot\cos(G\sqrt{N}e^{-r}t(a_M-a_M^{\dagger}))\nonumber\\ -\frac{i}{2}(b^{\dagger}b(0) + a_C^{\dagger}a_C(0)+1)\cdot\sin(G\sqrt{N}e^{-r}t(a_M-a_M^{\dagger})),
\end{split}
\end{equation}

\begin{equation}\label{a_M under H1}
    \begin{split}
        (a_M)^{(H_1)}(t)&= a_M(0)\chg{+}i\frac{G\sqrt{N}e^{-r}t}{2}(a_C^{\dagger}b^{\dagger}(0)-a_Cb(0)),\\
        (a_M^{\dagger})^{(H_1)}(t)&= a_M^{\dagger}(0)+i\frac{G\sqrt{N}e^{-r}t}{2}(a_C^{\dagger}b^{\dagger}(0)-a_Cb(0)),
    \end{split}
\end{equation}
Using Eq.~\eqref{a_M under H1} we can see that the transformation of \(a_M,\ a_M^{\dagger}\) under \(H_1\) will yield terms that, together with the results for \(H_0\) will be exponential terms with exponent proportional to \((G\sqrt{N}t)^3\), so we will neglect such terms in consistency with the rest of the analysis taking place. We note that $a_M$ and $a_M^\dagger$acquire the same increment here, since $[-i(a_C^\dagger b^\dagger-a_Cb)]^\dagger=-i(a_C^\dagger b^\dagger-a_Cb)$.
Using these results, we can write
\begin{equation}
    \begin{split}
        a_C^{0}&=a_C(0)\Big[\cos(\frac{G\sqrt{N}e^{-r}t}{2}(a_M-a_M^{\dagger}))\cosh(\frac{G\sqrt{N}e^{r}t}{2}(a_M+a_M^{\dagger}))+\sin(\frac{G\sqrt{N}e^{-r}t}{2}(a_M-a_M^{\dagger}))\sinh(\frac{G\sqrt{N}e^{r}t}{2}(a_M+a_M^{\dagger}))\Big]\\&-ib^{\dagger}(0)\Big[\cos(\frac{G\sqrt{N}e^{-r}t}{2}(a_M-a_M^{\dagger}))\sinh(\frac{G\sqrt{N}e^{r}t}{2}(a_M+a_M^{\dagger}))+\sin(\frac{G\sqrt{N}e^{-r}t}{2}(a_M-a_M^{\dagger}))\cosh(\frac{G\sqrt{N}e^{r}t}{2}(a_M+a_M^{\dagger}))\Big]
    \end{split}
\end{equation}

\begin{equation}
    \begin{split}
        (a_C^{\dagger}a_C)^{(0)}&=\frac{1}{2}(a_C^{\dagger}a_C-b^{\dagger}b-1)\\
        &+\frac{1}{2}(a_C^{\dagger}a_C+b^{\dagger}b+1)\cos(G\sqrt{N}e^{-r}t(a_M-a_M^{\dagger}))\cosh(G\sqrt{N}e^{r}t(a_M+a_M^{\dagger}))\\
        &-\frac{i}{2}(a_Cb+a_C^{\dagger}b^{\dagger})\sin(G\sqrt{N}e^{-r}t(a_M-a_M^{\dagger}))\cosh(G\sqrt{N}e^{r}t(a_M+a_M^{\dagger}))\\
        &+\frac{i}{2}(a_Cb-a_C^{\dagger}b^{\dagger})\sinh(G\sqrt{N}e^{r}t(a_M+a_M^{\dagger}))
    \end{split}
\end{equation}

\begin{equation}
    \begin{split}
        (a_C^{\dagger}a_C^{\dagger}+a_Ca_C)^{(0)}&=\frac{1}{2}(a_Ca_C+b^{\dagger}b^{\dagger}+a_C^{\dagger}a_C^{\dagger}+bb)\cos(G\sqrt{N}e^{-r}t(a_M-a_M^{\dagger}))\\&-2i(a_C^{\dagger}b+a_Cb^{\dagger})\sin(G\sqrt{N}e^{-r}t(a_M-a_M^{\dagger}))\\
        &+\frac{1}{2}(a_C^{\dagger}a_C^{\dagger}+a_Ca_C-b^{\dagger}b^{\dagger}-bb)\cosh(G\sqrt{N}e^{r}t(a_M+a_M^{\dagger}))\\
        &+i(a_C\chg{^{\dagger}}b^{\dagger}-a_Cb^{\dagger})\sin(G\sqrt{N}e^{-r}t(a_M-a_M^{\dagger}))\cosh(G\sqrt{N}e^{r}t(a_M+a_M^{\dagger}))
    \end{split}
\end{equation}

When combining the transformations induced by the propagators of \(H_0\) and \(H_1\) respectively, it is useful to write the functions depending on \(a_M,\ a_M^{\dagger}\) in a normal ordered form, using that for scalars \(A,\ B\) \(\exp(Aa_M+Ba_M^{\dagger})\) can be written as \(\exp(Aa_M)\exp(Ba_M^{\dagger})\exp(-AB/2)\) or as \(\exp(Ba_M^{\dagger})\exp(Aa_M)\exp(AB/2)\), therefore \(\exp(Aa_M)\exp(Ba_M^{\dagger})=\exp(AB)\exp(Ba_M^{\dagger})\exp(Aa_M)\). We will also use these expressions to write
\begin{equation}
    \begin{split}
        \exp(\frac{G\sqrt{N}e^{r}}{2}(a_M(0)+a_M^{\dagger}(0))t)=\exp(\frac{G^2 Ne^{2r}t^2}{8})\exp(\frac{G\sqrt{N}e^{r}t}{2}a_M^{\dagger}(0))\exp(\frac{G\sqrt{N}e^{r}t}{2}a_M(0))\\
        \exp(\frac{iG\sqrt{N}e^{-r}}{2}(a_M(0)-a_M^{\dagger}(0))t)=\exp(\frac{G^2 Ne^{-2r}t^2}{8})\exp(-\frac{iG\sqrt{N}e^{-r}t}{2}a_M^{\dagger}(0))\exp(+\frac{iG\sqrt{N}e^{-r}t}{2}a_M(0))
    \end{split}
\end{equation}

\begin{equation}
    \begin{split}
        &\sin\Big(\frac{G\sqrt{N}te^{-r}}{2}(a_M-a_M^{\dagger})\Big)\cosh\Big(\frac{G\sqrt{N}te^{r}}{2}(a_M+a_M^{\dagger})\Big)=\frac{1}{4i}\exp\Big(\frac{G^2Nt^2\cosh(2r)}{4}\Big)\cdot\\&\Big[\exp\Big(\frac{iG^2Nt^2}{4}\Big)\exp\Big(\frac{G\sqrt{N}t}{2}(e^{r}-ie^{-r})a_M^{\dagger}\Big)\exp\Big(\frac{G\sqrt{N}t}{2}(e^{r}+ie^{-r})a_M\Big)\\&+\exp\Big(\frac{-iG^2Nt^2}{4}\Big)\exp\Big(-\frac{G\sqrt{N}t}{2}(e^{r}+ie^{-r})a_M^{\dagger}\Big)\exp\Big(-\frac{G\sqrt{N}t}{2}(e^{r}-ie^{-r})a_M\Big)\\&-\exp\Big(-\frac{iG^2Nt^2}{4}\Big)\exp\Big(\frac{G\sqrt{N}t}{2}(e^{r}+ie^{-r})a_M^{\dagger}\Big)\exp\Big(\frac{G\sqrt{N}t}{2}(e^{r}-ie^{-r})a_M\Big)\\&-\exp\Big(\frac{iG^2Nt^2}{4}\Big)\exp\Big(-\frac{G\sqrt{N}t}{2}(e^{r}-ie^{-r})a_M^{\dagger}\Big)\exp\Big(-\frac{G\sqrt{N}t}{2}(e^{r}+ie^{-r})a_M\Big)\Big]
    \end{split}
\end{equation}

\begin{equation}
    \begin{split}
        &\cos\Big(\frac{G\sqrt{N}te^{-r}}{2}(a_M-a_M^{\dagger})\Big)\sinh\Big(\frac{G\sqrt{N}te^{r}}{2}(a_M+a_M^{\dagger})\Big)=\frac{1}{4}\exp\Big(\frac{G^2Nt^2\cosh(2r)}{4}\Big)\cdot\\&\Big[\exp\Big(\frac{iG^2Nt^2}{4}\Big)\exp\Big(\frac{G\sqrt{N}t}{2}(e^{r}-ie^{-r})a_M^{\dagger}\Big)\exp\Big(\frac{G\sqrt{N}t}{2}(e^{r}+ie^{-r})a_M\Big)\\&-\exp\Big(\frac{-iG^2Nt^2}{4}\Big)\exp\Big(-\frac{G\sqrt{N}t}{2}(e^{r}+ie^{-r})a_M^{\dagger}\Big)\exp\Big(-\frac{G\sqrt{N}t}{2}(e^{r}-ie^{-r})a_M\Big)\\&+\exp\Big(-\frac{iG^2Nt^2}{4}\Big)\exp\Big(\frac{G\sqrt{N}t}{2}(e^{r}+ie^{-r})a_M^{\dagger}\Big)\exp\Big(\frac{G\sqrt{N}t}{2}(e^{r}-ie^{-r})a_M\Big)\\&-\exp\Big(\frac{iG^2Nt^2}{4}\Big)\exp\Big(-\frac{G\sqrt{N}t}{2}(e^{r}-ie^{-r})a_M^{\dagger}\Big)\exp\Big(-\frac{G\sqrt{N}t}{2}(e^{r}+ie^{-r})a_M\Big)\Big]
    \end{split}
\end{equation}

\begin{equation}
    \begin{split}
        &\sin\Big(\frac{G\sqrt{N}te^{-r}}{2}(a_M-a_M^{\dagger})\Big)\sinh\Big(\frac{G\sqrt{N}te^{r}}{2}(a_M+a_M^{\dagger})\Big)=\frac{1}{4i}\exp\Big(\frac{G^2Nt^2\cosh(2r)}{4}\Big)\cdot\\&\Big[\exp\Big(\frac{iG^2Nt^2}{4}\Big)\exp\Big(\frac{G\sqrt{N}t}{2}(e^{r}-ie^{-r})a_M^{\dagger}\Big)\exp\Big(\frac{G\sqrt{N}t}{2}(e^{r}+ie^{-r})a_M\Big)\\&-\exp\Big(\frac{-iG^2Nt^2}{4}\Big)\exp\Big(-\frac{G\sqrt{N}t}{2}(e^{r}+ie^{-r})a_M^{\dagger}\Big)\exp\Big(-\frac{G\sqrt{N}t}{2}(e^{r}-ie^{-r})a_M\Big)\\&-\exp\Big(-\frac{iG^2Nt^2}{4}\Big)\exp\Big(\frac{G\sqrt{N}t}{2}(e^{r}+ie^{-r})a_M^{\dagger}\Big)\exp\Big(\frac{G\sqrt{N}t}{2}(e^{r}-ie^{-r})a_M\Big)\\&+\exp\Big(\frac{iG^2Nt^2}{4}\Big)\exp\Big(-\frac{G\sqrt{N}t}{2}(e^{r}-ie^{-r})a_M^{\dagger}\Big)\exp\Big(-\frac{G\sqrt{N}t}{2}(e^{r}+ie^{-r})a_M\Big)\Big]
    \end{split}
\end{equation}

\begin{equation}
    \begin{split}
        &\cos\Big(\frac{G\sqrt{N}te^{-r}}{2}(a_M-a_M^{\dagger})\Big)\cosh\Big(\frac{G\sqrt{N}te^{r}}{2}(a_M+a_M^{\dagger})\Big)=\frac{1}{4}\exp\Big(\frac{G^2Nt^2\cosh(2r)}{4}\Big)\cdot\\&\Big[\exp\Big(\frac{iG^2Nt^2}{4}\Big)\exp\Big(\frac{G\sqrt{N}t}{2}(e^{r}-ie^{-r})a_M^{\dagger}\Big)\exp\Big(\frac{G\sqrt{N}t}{2}(e^{r}+ie^{-r})a_M\Big)\\&+\exp\Big(\frac{-iG^2Nt^2}{4}\Big)\exp\Big(-\frac{G\sqrt{N}t}{2}(e^{r}+ie^{-r})a_M^{\dagger}\Big)\exp\Big(-\frac{G\sqrt{N}t}{2}(e^{r}-ie^{-r})a_M\Big)\\&+\exp\Big(-\frac{iG^2Nt^2}{4}\Big)\exp\Big(\frac{G\sqrt{N}t}{2}(e^{r}+ie^{-r})a_M^{\dagger}\Big)\exp\Big(\frac{G\sqrt{N}t}{2}(e^{r}-ie^{-r})a_M\Big)\\&+\exp\Big(\frac{iG^2Nt^2}{4}\Big)\exp\Big(-\frac{G\sqrt{N}t}{2}(e^{r}-ie^{-r})a_M^{\dagger}\Big)\exp\Big(-\frac{G\sqrt{N}t}{2}(e^{r}+ie^{-r})a_M\Big)\Big]
    \end{split}
\end{equation}

Now for the remaining part we notice that the change induced by \(\exp(t^2/2[H_0,H_1])\) on \(a_M, a_M^{\dagger}\) will result on exponentials depending on order of \(G\sqrt{N}t\) higher than \(2\), and therefore, we will neglect them according to our criteria. Given this, we will only need to deal with exponentials \(\exp(\frac{G^2 Nt^2}{4}\Big(\alpha_H(a_M^{2}-a_M^{\dagger 2})(\delta b + \delta b^{\dagger})+a_C^{\dagger}a_C(a_M^{2}-a_M^{\dagger 2})+2\alpha_H(a_C^2\delta b - a_C^{\dagger 2}\delta b^{\dagger})\Big))\) and \(\exp(\frac{G^2 N t^2}{4}\Big(\alpha_H^2(a_C^{2}-a_C^{\dagger 2})\Big)\). The first one contains terms in the exponent that either depend linearly on the parameter \(\alpha_H\) or are independent on \(\alpha\), so it is reasonable to assume that the transformation induced will be of smaller relevance. To gain some intuition on the impact of these terms, we will look at the BCH expansion to first order
\begin{equation}
    \begin{split}
        &\exp(-\frac{G^2 Nt^2}{4}A_1)\delta b \exp(\frac{G^2 Nt^2}{4}A_1)\approx \delta b + \frac{G^2Nt^2}{4}[\delta b, A_1] \\&=\delta b + \frac{G^2Nt^2}{4}(\alpha_H(a_M^2-a_M^{\dagger\ 2})-2\alpha_Ha_C^{\dagger\ 2}) 
    \end{split}
\end{equation}
\begin{equation}
    \begin{split}
        &\exp(-\frac{G^2 Nt^2}{4}A_1)a_C \exp(\frac{G^2 Nt^2}{4}A_1)\approx a_C + \frac{G^2Nt^2}{4}[a_C, A_1] \\&=a_C+\frac{G^2Nt^2}{4}(a_C(a_M^2-a_M^{\dagger\ 2})-4\alpha_Ha_C^{\dagger}\delta b^{\dagger})
    \end{split}
\end{equation}
As the exponential \(\exp(\frac{G^2 N t^2}{4}\Big(\alpha_H^2(a_C^{2}-a_C^{\dagger 2})\Big)\) does not affect \(a_M,\ a_M^{\dagger}\) or \(\delta b,\ \delta b^{\dagger}\), the expected values of the first order corrections induced by this transformation is zero. We will therefore neglect the influence of this transformation. Going back to \(\exp(\frac{G^2 N t^2}{4}\Big(\alpha_H^2(a_C^{2}-a_C^{\dagger 2})\Big)\), this term has the form of a squeezing transformation on the converted mode
\begin{equation}
    \begin{split}
        &\exp(-\frac{G^2 N t^2}{4}\Big(\alpha_H^2(a_C^{2}-a_C^{\dagger 2})\Big)a_C\exp(\frac{G^2 N t^2}{4}\Big(\alpha_H^2(a_C^{2}-a_C^{\dagger 2})\Big)=\\
        &a_C\cosh(\frac{G^2Nt^2\alpha_H^2}{2})-a_C^{\dagger}\sinh(\frac{G^2Nt^2\alpha_H^2}{2})
    \end{split}
\end{equation}
\begin{equation}
    \begin{split}
        &\exp(-\frac{G^2 N t^2}{4}\Big(\alpha_H^2(a_C^{2}-a_C^{\dagger 2})\Big)a_C^{\dagger}\exp(\frac{G^2 N t^2}{4}\Big(\alpha_H^2(a_C^{2}-a_C^{\dagger 2})\Big)=\\
        &a_C^{\dagger}\cosh(\frac{G^2Nt^2\alpha_H^2}{2})-a_C\sinh(\frac{G^2Nt^2\alpha_H^2}{2})
    \end{split}
\end{equation}
\begin{equation}
    \begin{split}
        &\exp(-\frac{G^2 N t^2}{4}\Big(\alpha_H^2(a_C^{2}-a_C^{\dagger 2})\Big)a_Ca_C\exp(\frac{G^2 N t^2}{4}\Big(\alpha_H^2(a_C^{2}-a_C^{\dagger 2})\Big)=\\
        &(a_Ca_C-a_C^{\dagger}a_C^{\dagger})+(a_C^{\dagger}a_C^{\dagger}+a_Ca_C)\frac{1}{2}\cosh(G^2 Nt^2\alpha_H^2)-(a_C^{\dagger}a_C+\frac{1}{2})\sinh(G^2Nt^2\alpha_H^2)
    \end{split}
\end{equation}
\begin{equation}
    \begin{split}
        &\exp(-\frac{G^2 N t^2}{4}\Big(\alpha_H^2(a_C^{2}-a_C^{\dagger 2})\Big)a_C^{\dagger}a_C\exp(\frac{G^2 N t^2}{4}\Big(\alpha_H^2(a_C^{2}-a_C^{\dagger 2})\Big)=\\
        &(a_C^{\dagger}a_C+\frac{1}{2})\cosh(G^2 Nt^2\alpha_H^2)-\frac{1}{2}-\frac{1}{2}(a_C^{\dagger}a_C^{\dagger}+a_Ca_C)\sinh(G^2Nt^2\alpha_H^2)
    \end{split}
\end{equation}
Combining the intermediate results, we obtain the following expectation values
\begin{equation}
    \begin{split}
        \langle a_C\rangle=\langle a_C^{\dagger}\rangle=0,
    \end{split}
\end{equation}
\begin{equation}
    \begin{split}
        \langle a_C^{\dagger}a_C^{\dagger}+a_Ca_C\rangle &= \frac{1}{2}(2\alpha_H^2-\sinh(G^2Nt^2\alpha_H^2))\exp\Big(\frac{G^2Ne^{-2r}t^2}{2}\Big)\\&-\frac{1}{2}(2\alpha_H^2+\sinh(G^2Nt^2\alpha_H^2))\exp\Big(\frac{G^2Ne^{2r}t^2}{2}\Big),
    \end{split}
\end{equation}
\begin{equation}
    \begin{split}
        \langle a_C^{\dagger}a_C\rangle &=\frac{1}{2}(\frac{1}{2}\cosh(G^2Nt^2\alpha_H^2)-\frac{3}{2}-\alpha_H^2)\\
        &+\frac{1}{2}(\frac{1}{2}\cosh(G^2Nt^2\alpha_H^2)+\frac{1}{2}+\alpha_H^2)\exp\Big(G^2Nt^2\cosh(2r)\Big)\cos(G^2Nt^2).
    \end{split}
\end{equation}
For the times considered, \(\exp\Big(G^2Nt^2\cosh(2r)\Big)\cos(G^2Nt^2)-\exp\Big(\frac{G^2Ne^{2r}t^2}{2}\Big)\approx 0\), \(\exp\Big(\frac{G^2Ne^{-2r}t^2}{2}\Big)-1\approx0\), which allows us to compact the approximate expressions for the variances as follows
\begin{equation}
    \begin{split}
        \langle \Delta X^2\rangle\approx \frac{1}{8}(\exp(-G^2Nt^2\alpha_H^2)-1)+\frac{1}{8}(\exp(-G^2Nt^2\alpha_H^2)+1)\exp(\frac{G^2Ne^{2r}t^2}{2}),
    \end{split}
\end{equation}
\begin{equation}
    \begin{split}
        \langle \Delta P^2\rangle\approx \frac{1}{8}(\exp(G^2Nt^2\alpha_H^2)-1-4\alpha_H^2)+\frac{1}{8}(\exp(G^2Nt^2\alpha_H^2)+1+4\alpha_H^2)\exp(\frac{G^2Ne^{2r}t^2}{2}),
    \end{split}
\end{equation}
Both replacements require $G^2Ne^{-2r}t^2\alpha_H^2\ll1$, i.e.\ $(G\sqrt{N}\alpha_H t)^2\ll e^{2r}$, since the second exponential multiplies a term of order $\alpha_H^2$; the compact expressions below are therefore restricted to large squeezing parameters and should not be applied for $r\lesssim2$.

\section{Semiclassical approximation for the molecules}\label{Semiclassical supplementary}
A different approach for treating this problem analytically is to make a semiclassical approximation on the operators corresponding to the molecules, replacing them by their expected values, as when using a mixing state with a much lower number of excitations, no significant changes are expected in the state of the molecules \cite{gonzalez2025entanglement}. The semiclassical interaction Hamiltonian is given by
\begin{equation}
    H_I=G\sqrt{N}(a_M^{\dagger}a_C b +a_C^{\dagger}b^{\dagger}a_M)\rightarrow H^{sc}_I=G\sqrt{N}\alpha_H(a_M^{\dagger}a_C+a_C^{\dagger}a_M),
\end{equation}
which represents a beam splitter interaction between the mixing mode and the converted mode. The solution for the Heisenberg equations for the operators \(a_M, a_C\) is given by
\begin{equation}
    \begin{split}
        a_M^{sc}(t)&=a_M(0)\cos(G\sqrt{N}\alpha_Ht)-ia_C(0)\sin(G\sqrt{N}\alpha_Ht),\\
        a_C^{sc}(t)&=a_C(0)\cos(G\sqrt{N}\alpha_Ht)-ia_M(0)\sin(G\sqrt{N}\alpha_Ht).
    \end{split}
\end{equation}
This solution provides a good description of the dynamics of the system as long as the mixing light is not strong enough to significantly alter the coherence created in the molecules. However, as the brightness of the mixing light increases, this assumption is no longer valid, and it is necessary to implement corrections to the semiclassical solutions. Besides, the semiclassical solution does not offer any insight into how the mixing and converted modes alter the state of the hydrogen molecules. In order to implement the corrections, we will consider the Heisenberg equations for the operators
\begin{equation}\label{Heisenberg_eqs}
    \begin{split}
        \frac{\partial a_M}{\partial t}&=-iG\sqrt{N}a_Cb,\\
        \frac{\partial a_C}{\partial t}&=-iG\sqrt{N}b^{\dagger}a_M,\\
        \frac{\partial b}{\partial t}&=-iG\sqrt{N}a_C^{\dagger}a_M,\\
    \end{split}
\end{equation}
and approximately write the operators involved in the problem as the semiclassical solution plus some small perturbation. In order to do so, we take into account that compared to the coherence generated in the \(b\) mode, the intensity of the mixing and converted fields will be significantly lower, so symbolically, we will consider the semiclassical solutions of the light fields to be of a lower perturbative order, that we will label with parameter \(\lambda\), that will later be taken to be one. These semiclassical solutions give rise to a perturbation of the coherence generated in the molecules, and such perturbation will be considered to be of order \(\lambda^2\). In a similar fashion, we will consider a perturbation of the semiclassical solutions of the light field to be of order \(\lambda^3\). Doing the same procedure, we extend these expressions to 5th order  in \(\lambda\)
\begin{equation}\label{expansionapp}
    \begin{split}
        &a_M\rightarrow  \lambda a_M^{sc}+\lambda^3\delta a_M +\lambda^5\delta^2 a_M,\\
        &a_C\rightarrow  \lambda a_C^{sc}+\lambda^3\delta a_C +\lambda^5\delta^2 a_C,\\
        &b\rightarrow b^{sc}+ \lambda^2\delta b + \lambda^4\delta^2 b,
    \end{split}
\end{equation}
where \(b^{sc}\) is simply the complex scalar \(\alpha_H\). We will consider that \(\{\delta a_M,\delta a_C,\delta b\}\) are a small perturbation with respect to the semiclassical solution, implying that the expected values of these operators are significantly smaller than those of the semiclassical solution.  The commutator, up to 4th order in parameter \(\lambda\), is given by the following expression:
\begin{equation}
    \begin{split}
        &[a_M,a_M^{\dagger}]\approx \lambda^2[a_M^{sc},a_M^{\dagger sc}]+\lambda^4[a_M^{sc},\delta a_M^{\dagger}]\\
    &[a_C,a_C^{\dagger}]\approx \lambda^2[a_C^{sc},a_C^{\dagger sc}]+\lambda^4[a_C^{sc},\delta a_C^{\dagger}]
    \end{split}
\end{equation}
where the deviation from the identity takes expected value \(G\sqrt{N}t\sinh^2(r)/2\alpha_H\)  for the initial value considered.

Using the expansion in Eq.~\eqref{expansionapp}, we can write the Heisenberg equations and group the terms in orders of \(\lambda\), keeping only terms up to order \(\lambda^3\) 
\begin{equation}
    \begin{split}
        \frac{\partial}{\partial t}\Big(\lambda a_M^{sc}+\lambda^3\delta a_M + \lambda^5\delta^2 a_M\Big)&\approx-iG\sqrt{N}\alpha_H\lambda a_C^{sc}-iG\sqrt{N}\alpha_H\lambda^3\delta a_C -iG\sqrt{N}\lambda^3a_C^{sc}\delta b\\&-iG\sqrt{N}\lambda^5\alpha_H\delta^2 a_C-iG\sqrt{N}\lambda^5\delta \delta b a_C -iG\sqrt{N}\lambda^5\delta^2 b a_C^{sc},\\
        \frac{\partial}{\partial t}\Big(\lambda a_{C}^{sc}+\lambda^3\delta a_{C} + \lambda^5\delta^2 a_C\Big)&\approx-iG\sqrt{N}\lambda\alpha_H a_M^{sc}-iG\sqrt{N}\alpha_H\lambda^3\delta a_M -iG\sqrt{N}\lambda^3 \delta b^{\dagger}a_M^{sc}\\&-iG\sqrt{N}\lambda^5\alpha_H\delta^2a_M-iG\sqrt{N}\lambda^5 \delta b^{\dagger}\delta a_M -iG\sqrt{N}\lambda^5\delta^2 b^{\dagger}a_M^{sc},\\
        \frac{\partial}{\partial t}\Big(\alpha_H+\lambda^2\delta b + +\lambda^4\delta^2 b\Big)&\approx-iG\sqrt{N}\lambda^2 a_C^{\dagger sc}a_M^{sc}-iG\sqrt{N}\lambda^4(a_C^{\dagger\ sc}\delta a_M + \delta a_C^{\dagger}a_M^{sc}),
    \end{split}
\end{equation}
Now we will group the equations in orders of \(\lambda\), retrieving the equations for the semiclassical solutions and finding equations for the perturbative terms considered
\begin{equation}
    \begin{split}
        \frac{\partial a_M^{sc}}{\partial t} &\approx-iG\sqrt{N}\alpha_H a_C^{sc},\  \frac{\partial a_C^{sc}}{\partial t} \approx-iG\sqrt{N}\alpha_H a_M^{sc}\\
        \frac{\partial \delta a_M}{\partial t} &\approx-iG\sqrt{N}\alpha_H\delta a_C -iG\sqrt{N}\delta ba_C^{sc},\\
        \frac{\partial \delta a_C}{\partial t}&\approx-iG\sqrt{N}\alpha_H\delta a_M -iG\sqrt{N} \delta b^{\dagger}a_M^{sc},\\
        \frac{\partial \delta b}{\partial t}&\approx-iG\sqrt{N} a_C^{\dagger sc}a_M^{sc},
    \end{split}
\end{equation}

First, we will consider the equation for \(\delta b\). Since, under the conditions for the semiclassical approximation, the expected value of \(b^{sc}\) is much larger than that of \(a_{M/C}^{sc}\), it is reasonable to retain only the first order terms that appear in the equations. Therefore, we write
\begin{equation}
    \begin{split}
        \frac{\partial \delta b}{\partial t}&\approx-iG\sqrt{N}a_M^{sc}a_C^{\dagger sc}\\
        \frac{\partial \delta b^{\dagger}}{\partial t}&\approx iG\sqrt{N}a_M^{\dagger\ sc}a_C^{sc}
    \end{split}
\end{equation}
As the semiclassical solution for \(a_{M/C}^{sc}\) is known, this correction can be found by direct integration, yielding
\begin{equation}
    \begin{split}
        \delta b&= -\frac{iG\sqrt{N}t}{2}(a_M(0)a_C^{\dagger}(0)+a_C(0)a_M^{\dagger}(0))-\frac{i}{4\alpha_H}(a_M(0)a_C^{\dagger}(0)-a_M^{\dagger}(0)a_C(0))\sin(2G\sqrt{N}\alpha_Ht)\\
        &+\frac{1}{4\alpha_H}(a_M^{\dagger}(0)a_M(0)-a_C^{\dagger}(0)a_C(0))(1-\cos(2G\sqrt{N}\alpha_Ht)),
    \end{split}
\end{equation}
where at time zero, this correction term vanishes. Using this, the correction to the number of molecular excitations is
\begin{equation}
    \begin{split}
        b^{\dagger}b(t)&\approx \alpha_H^2+\alpha_H(\delta b + \delta b^{\dagger})\\&=\alpha_H^2-i(a_M(0)a_C^{\dagger}(0)-a_M^{\dagger}(0)a_C(0))\sin(2G\sqrt{N}\alpha_H t) + (a_M^{\dagger}(0)a_M(0)-a_C^{\dagger}(0)a_C(0))\sin^{2}(G\sqrt{N}\alpha_H t).
    \end{split}
\end{equation}
This correction will now be used to compute the corrections for the ladder operators of the light modes. The correction \(\delta b\) will appear in the inhomogeneous term in the equations for \(\delta a_M,\ \delta a_C\) 
Using these previous results, we can solve the equations to obtain the corrections
\begin{equation}
    \begin{split}
        \delta a_M &= A(t)\cos(G\sqrt{N}\alpha_Ht)-iB(t)\sin(G\sqrt{N}\alpha_Ht),\\
        \delta a_C &= B(t)\cos(G\sqrt{N}\alpha_Ht)-iA(t)\sin(G\sqrt{N}\alpha_Ht),
    \end{split}
\end{equation}
with \(A(t),\ B(t)\) given by
\begin{equation}
    \begin{split}
        A(t)&=i\Big(\frac{\sin(2G\sqrt{N}\alpha_Ht)}{8\alpha_H^2}-\frac{G\sqrt{N}t\cos(2G\sqrt{N}\alpha_Ht)}{4\alpha_H}\Big)(a_M(0)a_M(0)a_C^{\dagger}(0)+a_M^{\dagger}(0)a_M(0)a_C(0))\\
        &+\Big(\frac{\sin^2(G\sqrt{N}\alpha_Ht)}{4\alpha_H^2}-\frac{G\sqrt{N}t\sin(2G\sqrt{N}\alpha_Ht)}{4\alpha_H}\Big)(a_M^{\dagger}(0)a_C(0)a_C(0)+a_M(0)a_C^{\dagger}(0)a_C(0))\\
        &+\frac{\cos(2G\sqrt{N}\alpha_Ht)-1}{8\alpha_H^2}(a_M(0)a_C^{\dagger}(0)a_C(0)-a_M^{\dagger}(0)a_C(0)a_C(0))\\
        &+i\Big(\frac{\sin(2G\sqrt{N}\alpha_Ht)}{8\alpha_H^2}-\frac{G\sqrt{N}t}{4\alpha_H}\Big)(a_M^{\dagger}(0)a_M(0)a_C(0)-a_C^{\dagger}(0)a_C(0)a_C(0))
    \end{split}
\end{equation}

\begin{equation}
    \begin{split}
        B(t)&=-i\Big(\frac{\sin(2G\sqrt{N}\alpha_Ht)}{8\alpha_H^2}-\frac{G\sqrt{N}t\cos(2G\sqrt{N}\alpha_Ht)}{4\alpha_H}\Big)(a_C(0)a_C(0)a_M^{\dagger}(0)+a_C^{\dagger}(0)a_C(0)a_M(0))\\
        &-\Big(\frac{\sin^2(G\sqrt{N}\alpha_Ht)}{4\alpha_H^2}-\frac{G\sqrt{N}t\sin(2G\sqrt{N}\alpha_Ht)}{4\alpha_H}\Big)(a_C^{\dagger}(0)a_M(0)a_M(0)+a_C(0)a_M^{\dagger}(0)a_M(0))\\
        &-\frac{\cos(2G\sqrt{N}\alpha_Ht)-1}{8\alpha_H^2}(a_C(0)a_M^{\dagger}(0)a_M(0)-a_C^{\dagger}(0)a_M(0)a_M(0))\\
        &-i\Big(\frac{\sin(2G\sqrt{N}\alpha_Ht)}{8\alpha_H^2}-\frac{G\sqrt{N}t}{4\alpha_H}\Big)(a_C^{\dagger}(0)a_C(0)a_M(0)-a_M^{\dagger}(0)a_M(0)a_M(0))
    \end{split}
\end{equation}
The expressions for \(A(t)\) and \(B(t)\) are antisymmetrical under exchange of \(C\) and \(M\), due to the presence of \(\delta b\) in the equation for \(\delta a_{M}\) and \(\delta b^{\dagger}\) in the equation for \(\delta a_C\), which breaks the symmetry between the modes that appears in the original semiclassical equation without the perturbation terms.
To first order, the correction to the photon number is given by
\begin{equation}
    \begin{split}
        &a_M^{\dagger}a_M(t)\approx a_M^{\dagger\ sc}a_M^{sc}+a_M^{\dagger\ sc}\delta a_M + \delta a_M^{\dagger}a_M^{sc}\\
        &a_C^{\dagger}a_C(t)\approx a_C^{\dagger\ sc}a_C^{sc}+a_C^{\dagger\ sc}\delta a_C + \delta a_C^{\dagger}a_C^{sc}
    \end{split}
\end{equation}
If we consider the initial state to be \(S_M(r)\ket{0}_M\ket{0}_C\ket{\alpha_H}_H\), where \(S_M(r)\) is a single mode squeezing operator acting on the mixing state, the expected values of the correction terms are given by
\begin{equation}
    \begin{split}
        \braket{\delta b}=\frac{\sinh^2(r)}{2\alpha_H}\sin^2(G\sqrt{N}\alpha_Ht)
    \end{split}
\end{equation}
\begin{equation}
    \begin{split}
        &\braket{a_C^{\dagger}a_C(t)}=\sinh^2(r)\sin^2(G\sqrt{N}\alpha_Ht)\\&+\big(\frac{G\sqrt{N}}{4\alpha_H}t-\frac{1}{8\alpha_H^2}\sin(2G\sqrt{N}\alpha_Ht)\big)\sin(G\sqrt{N}\alpha_Ht)\cos(G\sqrt{N}\alpha_Ht)(2\sinh^2(r)\cosh^2(r)+4\sinh^4(r))
    \end{split}
\end{equation}
\begin{equation}\label{n_H_expected_value}
    \begin{split}
        &\braket{b^{\dagger}b(t)}=\alpha_H^2+\sinh^2(r)\sin^2(G\sqrt{N}\alpha_Ht),
    \end{split}
\end{equation}
Note that the result presented in Eq.\ref{n_H_expected_value} reflects, to first order in \(a_C^{\dagger}a_C\), the conservation of $n_b-n_C$, as $[H_I^M,\,b^{\dagger}b-a_C^{\dagger}a_C]=0$, so $\langle b^\dagger b\rangle(t)=\alpha_H^2+\langle a_C^\dagger a_C\rangle(t)$ identically. Eq.~(\ref{expansionapp}) inherits its accuracy entirely from that of $\braket{a_C^{\dagger}a_C}$. Together with $[H_I^M,\,a_M^{\dagger}a_M+a_C^{\dagger}a_C]=0$ this provides two exact constraints that we use to monitor the accuracy of the numerical cumulant solution.

\begin{figure}[h]
\centering
\includegraphics[width=0.65\textwidth]{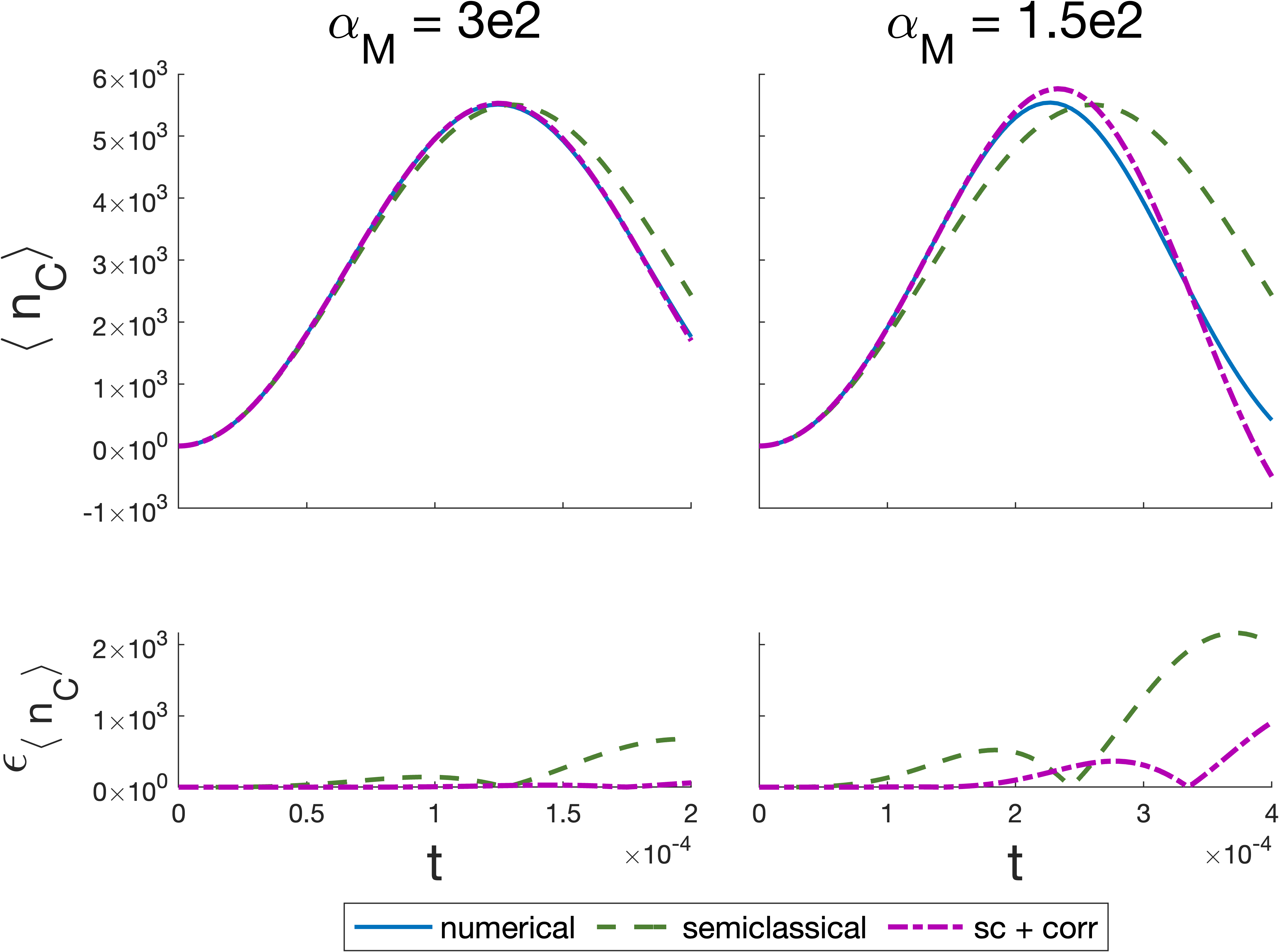}
\caption{Expected value of the number of converted photons (left) for the numerical simulations, the semiclassical approximation and the semiclassical approximation with corrections, and error (right) of the semiclassical and corrected semiclassical approximations. The parameters used are \(N=1.8\times 10^{18}\), \(G=3\times 10^{-8}\) Hz, \(r=5\). The left \chg{panels} have \(\alpha_H=3\chg{\times}10^2\) and the right ones, \(\alpha_H=1.5\times 10^{2}\).}
\label{sc_corr_fig}
\end{figure}
In Fig.~\ref{sc_corr_fig}, we can see the correction to the semiclassical approximation for the number of converted photons. Although the semiclassical approximation still gives a good qualitative description of the behavior of the system, the correction provides a better fit to the numerical results. However, it must be noted that when the number of photons of the mixing light approaches half the number of excitations in the molecules, the approximations made are no longer valid, as the result obtained is unphysical, yielding a negative number of photons. This is due to the presence of secular terms linear in time, $G\sqrt Nt/4\alpha_H$, when applying naive perturbation theory. To correct for this, the Lindstedt-Poincaré method \cite{lindstedt1882wiss, poincare1899methodes} can be applied to the differential equation corresponding to the expected values of operators of interest, allowing to obtain results for said expected values without secular terms. See Sec.~\ref{Lindstedt_Poincare} for more details.

\subsection{Quadrature variances for first order perturbation theory}
In this section, we will again consider the initial state \(S_M(r)\ket{0}_M\ket{0}_C\ket{\alpha_H}_H\), and study the variances of the field quadratures both for the semiclassical approximation and for the semiclassical approximation including the corrections introduced. The dimensionless quadrature operators are defined as 
\begin{equation}
    \begin{split}
        X=\frac{a_C+a_C^{\dagger}}{2}, \ P=\frac{a_C-a_C^{\dagger}}{2i},
    \end{split}
\end{equation}
and the variances are given by
\begin{equation}
    \begin{split}
        &\braket{\Delta X^2}=\frac{1}{4}(2\braket{a_C^{\dagger}a_C}+1+\braket{a_C^{\dagger}a_C^{\dagger}}+\braket{a_Ca_C}-\braket{a_C}^2-2\braket{a_C^{\dagger}}\braket{a_C}-\braket{a_C^{\dagger}}^2),\\
        &\braket{\Delta P^2}=\frac{1}{4}(2\braket{a_C^{\dagger}a_C}+1-\braket{a_C^{\dagger}a_C^{\dagger}}-\braket{a_Ca_C}-\braket{a_C}^2+2\braket{a_C^{\dagger}}\braket{a_C}-\braket{a_C^{\dagger}}^2)
    \end{split}
\end{equation}
fulfilling, for the vacuum state, \(\braket{\Delta P^2}_{vac}=\braket{\Delta X^2}_{vac}=1/4\). Using the semiclassical approximations with corrections previously presented, we derived some of the intermediate results for computing the variances
\begin{equation}
    \begin{split}
        \langle a_C\rangle &\approx \langle a_C^{sc}\rangle + \langle \delta a_C\rangle=0,
    \end{split}
\end{equation}
\begin{equation}
    \begin{split}
        \langle a_C^{\dagger}a_C\rangle &\approx \langle a_C^{\dagger\ sc}a_C^{sc}\rangle + \langle \delta a_C^{\dagger}a_C^{sc}\rangle + \langle a_C^{\dagger\ sc}\delta a_C\rangle=\\
        &\sin^2(G\sqrt{N}\alpha_Ht)\langle a_M^{\dagger}(0)a_M(0)\rangle\\&-\Big(\frac{\sin(2G\sqrt{N}\alpha_H t)}{8\alpha_H^2}-\frac{G\sqrt{N}t}{4\alpha_H}\Big)\sin(G\sqrt{N}\alpha_Ht)\cos(G\sqrt{N}\alpha_Ht)\langle 2a_M^{\dagger}(0)a_M^{\dagger}(0)a_M(0)a_M(0)\rangle
    \end{split}
\end{equation}
\begin{equation}
\begin{split}
        \langle a_Ca_C\rangle &\approx \langle a_C^{ sc}a_C^{sc}\rangle + \langle \delta a_Ca_C^{sc}\rangle + \langle a_C^{sc}\delta a_C\rangle=\\
        &-\sin^2(G\sqrt{N}\alpha_Ht)\langle a_M(0)a_M(0)\rangle\\&+\Big(\frac{\sin(2G\sqrt{N}\alpha_H t)}{8\alpha_H^2}-\frac{G\sqrt{N}t}{4\alpha_H}\Big)\sin(G\sqrt{N}\alpha_Ht)\cos(G\sqrt{N}\alpha_Ht)\langle 2a_M^{\dagger}(0)a_M(0)a_M(0)a_M(0)\rangle
    \end{split}
\end{equation}
\begin{equation}
    \begin{split}
        \langle\Delta X^2\rangle_{sc}=\frac{1}{4}(1+(e^{-2r}-1)\sin^2(G\sqrt{N}\alpha_Ht))
    \end{split}
\end{equation}
\begin{equation}
    \begin{split}
        \langle\Delta X^2\rangle_{sc+\delta}&=\frac{1}{4}(1+(e^{-2r}-1)\sin^2(G\sqrt{N}\alpha_Ht))\\
        &+\frac{1}{4}(4\cosh^2(r)\sinh^2(r)+8\sinh^4(r)-12\sinh^3(r)\cosh(r))\cdot\\
        &(\frac{G\sqrt{N}t}{4\alpha_H}-\frac{1}{8\alpha_H\chg{^2}}\sin(2G\sqrt{N}\alpha_Ht))\cos(G\sqrt{N}\alpha_Ht)\sin(G\sqrt{N}\alpha_Ht)
    \end{split}
\end{equation}
\begin{equation}
    \begin{split}
        \langle\Delta P^2\rangle_{sc}=\frac{1}{4}(1+(e^{2r}-1)\sin^2(G\sqrt{N}\alpha_Ht))
    \end{split}
\end{equation}
\begin{equation}
    \begin{split}
        \langle\Delta P^2\rangle_{sc+\delta}&=\frac{1}{4}(1+(e^{2r}-1)\sin^2(G\sqrt{N}\alpha_Ht))\\
        &+\frac{1}{4}(4\cosh^2(r)\sinh^2(r)+8\sinh^4(r)+12\sinh^3(r)\cosh(r))\cdot\\
        &(\frac{G\sqrt{N}t}{4\alpha_H}-\frac{1}{8\alpha_H\chg{^2}}\sin(2G\sqrt{N}\alpha_Ht))\cos(G\sqrt{N}\alpha_Ht)\sin(G\sqrt{N}\alpha_Ht)
    \end{split}
\end{equation}

\subsection{Poincaré-Lindstedt peturbation theory for expectation values}\label{Lindstedt_Poincare}
In order to overcome the consistency issues that arise when applying conventional perturbation theory, we will use the Lindstedt-Poincaré method \cite{lindstedt1882wiss, poincare1899methodes} that will allow us to write evolution equations for the magnitudes of interest using a renormalised conversion frequency. In order to apply this technique, we will make use of the expression for \(\delta b\) that was previously obtained in Sec.~\ref{Semiclassical supplementary}, as well as the semiclassical solutions of \(a_M^{sc},\ a_C^{sc}\). We will consider the Heisenberg equation for the number of converted photons,
\begin{equation}
    \begin{split}
        \frac{\partial}{\partial t}a_C^{\dagger}a_C = iG\sqrt{N}(a_M^{\dagger}ba_C - a_C^{\dagger}b^{\dagger}a_M),
    \end{split}
\end{equation}
and, once again, as in Eq.~\eqref{expansionapp} we will consider that \(a_C, a_M\) depends on the odd orders of a small parameter \(\lambda\), while \(b\) depends on the even orders.
\begin{equation}\label{expansion_nc}
    \begin{split}
        &a_M^{\dagger}a_C\rightarrow  \lambda^2 (a_M^{\dagger }a_C)^{sc}+\lambda^4\delta a_M^{\dagger}a_C +\lambda^6\delta^2 a_M^{\dagger}a_C,\\
         &a_C^{\dagger}a_M\rightarrow  \lambda^2 (a_C^{\dagger }a_M)^{sc}+\lambda^4\delta a_C^{\dagger}a_M +\lambda^6\delta^2 a_C^{\dagger}a_M,\\
        &b\rightarrow b^{sc}+ \lambda^2\delta b + \lambda^4\delta^2 b,
    \end{split}
\end{equation}
We will consider the parametrization of time \(t\rightarrow s,\ s=qt\), with \(q\) a scalar parameter. We will consider that \(q\) can be expanded as \(q\approx 1+q_2\lambda^2 + q_4\lambda^4 + ...\). Using this, we obtain the following expansion
\begin{equation}
    \begin{split}
        &(1+q_2\lambda^2 + q_4\lambda^4)\frac{\partial}{\partial s}(\lambda^2 (a_C^{\dagger }a_C)^{sc}+\lambda^4\delta a_C^{\dagger}a_C +\lambda^6\delta^2 a_C^{\dagger}a_C)\approx iG\sqrt{N}\lambda^2\alpha_H((a_M^{\dagger}a_C)^{sc}-(a_C^{\dagger}a_M)^{sc})\\&+iG\sqrt{N}\lambda^4((a_M^{\dagger\ sc}\delta ba_C^{sc}-a_C^{\dagger\ sc}\delta b^{\dagger}a_M^{sc}+ \alpha_H(\delta a_M^{\dagger}a_C-\delta a_C^{\dagger}a_M) )\\
        &+iG\sqrt{N}\lambda^6( (a_M^{\dagger\ sc}\delta^2 ba_C^{sc}-a_C^{\dagger\ sc}\delta^2 b^{\dagger}a_M^{sc}+\delta a_M^{\dagger}\delta b\delta a_C-\delta a_C^{\dagger}\delta b^{\dagger}\delta a_M+\alpha_H(\delta^2 a_M^{\dagger}a_C-\delta^2 a_C^{\dagger}a_M)),
    \end{split}
\end{equation}
and grouping the terms of the same order, we obtain the following equations for the semiclassical solution and for the first order correction
\begin{equation}
    \begin{split}
        &\frac{\partial}{\partial s}(a_C^{\dagger }a_C)^{sc}=iG\sqrt{N}\alpha_H((a_M^{\dagger}a_C)^{sc}-(a_C^{\dagger}a_M)^{sc})\\
        &\frac{\partial}{\partial s} \delta a_C^{\dagger}a_C = -q_1\frac{\partial}{\partial s}(a_C^{\dagger }a_C)^{sc}+iG\sqrt{N}\lambda^3(a_M^{\dagger\ sc}\delta ba_C^{sc}-(a_C^{\dagger\ sc}\delta b^{\dagger}a_M^{sc}+ \alpha_H(\delta a_M^{\dagger}a_C-\delta a_C^{\dagger}a_M) )
    \end{split}
\end{equation}
Operating similarly for \(a_M^{\dagger}a_M\) and for \(a_M^{\dagger}a_C- a_C^{\dagger}a_M\) we obtain
\begin{equation}
    \begin{split}
        &\frac{\partial}{\partial s}(a_C^{\dagger }a_C-a_M^{\dagger}a_M)^{sc}=2iG\sqrt{N}\alpha_H((a_M^{\dagger}a_C)^{sc}-(a_C^{\dagger}a_M)^{sc})\\
        &\frac{\partial}{\partial s} (\delta a_C^{\dagger}a_C - \delta a_M^{\dagger}a_M)= -q_1\frac{\partial}{\partial s}(a_C^{\dagger }a_C-a_M^{\dagger}a_M)^{sc}+2iG\sqrt{N}(a_M^{\dagger\ sc}\delta ba_C^{sc}-a_C^{\dagger\ sc}\delta b^{\dagger}a_M^{sc}+ \alpha_H(\delta a_M^{\dagger}a_C-\delta a_C^{\dagger}a_M) )
    \end{split}
\end{equation}

\begin{equation}
    \begin{split}
        &\frac{\partial}{\partial s}(a_M^{\dagger }a_C-a_C^{\dagger}a_M)^{sc}=2iG\sqrt{N}\alpha_H(a_C^{\dagger}a_C-a_M^{\dagger}a_M)^{sc}\\
        &\frac{\partial}{\partial s} (\delta a_M^{\dagger}a_C - \delta a_C^{\dagger}a_M)= -q_1\frac{\partial}{\partial s}(a_M^{\dagger }a_C-a_C^{\dagger}a_M)^{sc}\\&+iG\sqrt{N}(a_C^{\dagger\ sc}\delta ba_C^{sc}-a_M^{\dagger\ sc}\delta ba_M^{sc}+a_C^{\dagger\ sc}\delta b^{\dagger}a_C^{sc}-a_M^{\dagger\ sc}\delta b^{\dagger}a_M^{sc}+ 2\alpha_H(\delta a_C^{\dagger}a_C-\delta a_M^{\dagger}a_M) )
    \end{split}
\end{equation}
Using the result obtained for \(\delta b,\ \delta b^{\dagger}\), and taking expectation values over the initial state considered we obtain, renaming
\begin{equation}
    \begin{split}
        f(s) &= \braket{\delta a_C^{\dagger}a_C - \delta a_M^{\dagger}a_M},\\
        g(s) &= \braket{\delta a_M^{\dagger}a_C - \delta a_C^{\dagger}a_M},
    \end{split}
\end{equation}
\begin{equation}
    \begin{split}
        \frac{\partial f(s)}{\partial s} &= 2iG\sqrt{N}\alpha_H g(s)-q_12G\sqrt{N}\alpha_H\sinh^2(r)\sin(2G\sqrt{N}\alpha_H s)\\&+2iG\sqrt{N}\Big(-\frac{i}{8\alpha_H}\sinh^2(r)(\cosh^2(r)+2\sinh^2(r))(2\sin(2G\sqrt{N}\alpha_Hs)-\sin(4G\sqrt{N}\alpha_Hs))\Big)
    \end{split}
\end{equation}

\begin{equation}
    \begin{split}
        \frac{\partial g(s)}{\partial s} &= 2iG\sqrt{N}\alpha_H f(s)+q_12iG\sqrt{N}\alpha_H\sinh^2(r)\cos(2G\sqrt{N}\alpha_Hs)\\&+iG\sqrt{N}\Big(-\frac{1}{4\alpha_H}\sinh^2(r)(\cosh^2(r)+2\sinh^2(r))(2\cos(2G\sqrt{N}\alpha_Hs)-1-\cos(4G\sqrt{N}\alpha_Hs))\Big)
    \end{split}
\end{equation}
By making
\begin{equation}
    q_1=\frac{\cosh^2(r)+2\sinh^2(r)}{4\alpha_H^2},
\end{equation}
the resulting equations are 
\begin{equation}
    \begin{split}
        \frac{\partial f(s)}{\partial s} &= 2iG\sqrt{N}\alpha_H g(s)-\frac{G\sqrt{N}}{4\alpha_H}\sinh^2(r)(\cosh^2(r)+2\sinh^2(r))\sin(4G\sqrt{N}\alpha_Hs),
    \end{split}
\end{equation}

\begin{equation}
    \begin{split}
        \frac{\partial g(s)}{\partial s} &= 2iG\sqrt{N}\alpha_H f(s)+i\frac{G\sqrt{N}}{4\alpha_H}\sinh^2(r)(\cosh^2(r)+2\sinh^2(r))(1+\cos(4G\sqrt{N}\alpha_Hs)),
    \end{split}
\end{equation}
Using that \(f(0)=g(0)=0\), and changing again to the variable \(t\), we obtain the following solution
\begin{equation}
    \begin{split}
        &f(t)=-\frac{1}{4\alpha_H^2}\sinh^2(r)(\cosh^2(r)+2\sinh^2(r))\sin^2(2G\sqrt{N}\alpha_Ht(1+q_1)),\\
        &g(t)=i\frac{1}{4\alpha_H^2}\sinh^2(r)(\cosh^2(r)+2\sinh^2(r))\sin(4G\sqrt{N}\alpha_Ht(1+q_1)),\\
    \end{split}
\end{equation}
As \(a_M^{\dagger}a_M + a_C^{\dagger}a_C\) is a conserved quantity of the system, and initially \(\braket{a_M^{\dagger}a_M + a_C^{\dagger}a_C}=\sinh^2(r)\), we finally find
\begin{equation}
    \begin{split}
        \braket{a_C^{\dagger}a_C}\approx \sinh^2(r)\sin^2(G\sqrt{N}\alpha_H t(1+q_1))-\frac{1}{8\alpha_H^2}\sinh^2(r)(\cosh^2(r)+2\sinh^2(r))\sin^2(2G\sqrt{N}\alpha_Ht(1+q_1))
    \end{split}
\end{equation}
Proceeding in a similar fashion, we obtain the following set of equations
\begin{equation}
    \begin{split}
        &\frac{\partial}{\partial s}\braket{a_Ca_C}^{sc}=-2iG\sqrt{N}\alpha_H\braket{a_Ma_C}^{sc},\\
        &\frac{\partial}{\partial s}\braket{a_Ma_M}^{sc}=-2iG\sqrt{N}\alpha_H\braket{a_Ma_C}^{sc},\\
        &\frac{\partial}{\partial s}\braket{a_Ma_C}^{sc}=-iG\sqrt{N}\alpha_H\braket{a_Ma_M+a_Ca_C}^{sc},
    \end{split}
\end{equation}
\begin{equation}
    \begin{split}
        &\frac{\partial}{\partial s}\braket{\delta a_Ca_C} =-l_1\frac{\partial}{\partial s}\braket{a_Ca_C}^{sc}-2iG\sqrt{N}\alpha_H\braket{\delta a_Ma_C}-2iG\sqrt{N}\braket{\delta b^{\dagger} a_M^{sc} a_C^{sc}},\\
        &\frac{\partial}{\partial s}\braket{\delta a_Ma_M} =-l_1\frac{\partial}{\partial s}\braket{a_Ma_M}^{sc}-2iG\sqrt{N}\alpha_H\braket{\delta a_Ma_C}-2iG\sqrt{N}\braket{\delta b a_M^{sc} a_C^{sc}},\\
        &\frac{\partial}{\partial s}\braket{\delta a_Ma_C} =-l_1\frac{\partial}{\partial s}\braket{a_Ma_C}^{sc}-iG\sqrt{N}\alpha_H\braket{\delta a_Ma_M+\delta a_C a_C}-iG\sqrt{N}\braket{\delta b^{\dagger}a_M^{sc}a_M^{sc}+\delta b a_C^{sc}a_C^{sc}},\\
    \end{split}
\end{equation}
and taking expectation values we obtain
\begin{equation}
    \begin{split}
        \frac{\partial}{\partial s}\braket{\delta a_Ca_C} &=l_1G\sqrt{N}\alpha_H\sinh(r)\cosh(r)\sin(2G\sqrt{N}\alpha_Hs)-2iG\sqrt{N}\alpha_H\braket{\delta a_Ma_C}\\&-\frac{3G\sqrt{N}}{8\alpha_H}\cosh(r)\sinh^3(r)(2\sin(2G\sqrt{N}\alpha_Hs)-\sin(4G\sqrt{N}\alpha_Hs)),\\
        \frac{\partial}{\partial s}\braket{\delta a_Ma_C} &=l_1iG\sqrt{N}\alpha_H\sinh(r)\cosh(r)\cos(2G\sqrt{N}\alpha_Hs)-iG\sqrt{N}\alpha_H\braket{\delta a_Ma_M + \delta a_Ca_C}\\&-i\frac{3G\sqrt{N}\cosh(r)\sinh^3(r)}{8\alpha_H}(2\cos(2G\sqrt{N}\alpha_Hs)-1-\cos(4G\sqrt{N}\alpha_Hs)),\\
        \frac{\partial}{\partial s}\braket{\delta a_Ma_M} &=l_1G\sqrt{N}\alpha_H\sinh(r)\cosh(r)\sin(2G\sqrt{N}\alpha_Hs)-2iG\sqrt{N}\alpha_H\braket{\delta a_Ma_C}\\&-\frac{3G\sqrt{N}}{8\alpha_H}\cosh(r)\sinh^3(r)(2\sin(2G\sqrt{N}\alpha_Hs)-\sin(4G\sqrt{N}\alpha_Hs)),\\
    \end{split}
\end{equation}
by choosing 
\begin{equation}
    l_1 = \frac{3\sinh^2(r)}{4\alpha_H^2},
\end{equation}
we obtain
\begin{equation}
    \begin{split}
        \frac{\partial}{\partial s}\braket{\delta a_Ca_C} &=-2iG\sqrt{N}\alpha_H\braket{\delta a_Ma_C}+\frac{3G\sqrt{N}}{8\alpha_H}\cosh(r)\sinh^3(r)\sin(4G\sqrt{N}\alpha_Hs),\\
        \frac{\partial}{\partial s}\braket{\delta a_Ma_C} &=-iG\sqrt{N}\alpha_H\braket{\delta a_Ma_M + \delta a_Ca_C}+i\frac{3G\sqrt{N}\cosh(r)\sinh^3(r)}{8\alpha_H}(1+\cos(4G\sqrt{N}\alpha_Hs)),\\
        \frac{\partial}{\partial s}\braket{\delta a_Ma_M} &=-2iG\sqrt{N}\alpha_H\braket{\delta a_Ma_C}+\frac{3G\sqrt{N}}{8\alpha_H}\cosh(r)\sinh^3(r)\sin(4G\sqrt{N}\alpha_Hs),\\
    \end{split}
\end{equation}
Solving these equations, we finally obtain
\begin{equation}
    \begin{split}
        \braket{a_Ca_C}\approx-\sin^2(G\sqrt{N}\alpha_Ht(1+l_1))\sinh(r)\cosh(r)+\frac{3}{8\alpha_H^2}\cosh(r)\sinh^3(r)\sin^2(2G\sqrt{N}\alpha_Ht(1+l_1))
    \end{split}
\end{equation}

Now we will apply the same technique for \(\braket{\Delta X^2}\) and  \(\braket{\Delta P^2}\). Starting with \(\braket{\Delta X^2}\)  the first order correction can be obtained by considering the following set of Heisenberg equations

\begin{equation}
    \begin{split}
        &\frac{\partial}{\partial t}(2a_C^{\dagger}a_C+ a_C^{\dagger}a_C^{\dagger} + a_Ca_C )= i2G\sqrt{N}(a_M^{\dagger}a_C^{\dagger}b-b^{\dagger}a_Ma_C+a_M^{\dagger}ba_C - a_C^{\dagger}b^{\dagger}a_M),\\
        &\frac{\partial}{\partial t}(a_M^{\dagger}a_C^{\dagger}-a_Ma_C + a_M^{\dagger}a_C - a_C^{\dagger}a_M )=\\& iG\sqrt{N}(a_M^{\dagger}a_M^{\dagger}b-b^{\dagger}a_Ma_M+ -a_M^{\dagger}ba_M -a_M^{\dagger}b^{\dagger}a_M + a_C^{\dagger}a_C^{\dagger}b^{\dagger} + ba_Ca_C- a_C^{\dagger}b^{\dagger}a_C + a_C^{\dagger}ba_C ),\\
        &\frac{\partial}{\partial t}(2a_M^{\dagger}a_M - a_M^{\dagger}a_M^{\dagger}-a_Ma_M )= -2iG\sqrt{N}((a_M^{\dagger}a_C^{\dagger}b^{\dagger}-ba_Ma_C+a_M^{\dagger}ba_C - a_C^{\dagger}b^{\dagger}a_M)),
    \end{split}
\end{equation}

\begin{equation}
    \begin{split}
        &\frac{\partial}{\partial s}(2a_C^{\dagger}a_C+ a_C^{\dagger}a_C^{\dagger}+ a_Ca_C )^{sc}= 2iG\sqrt{N}\alpha_H(a_M^{\dagger}a_C^{\dagger}-a_Ma_C+a_M^{\dagger}a_C - a_C^{\dagger}a_M )^{sc},\\
        &\frac{\partial}{\partial s}(a_M^{\dagger}a_C^{\dagger}-a_Ma_C + a_M^{\dagger}a_C - a_C^{\dagger}a_M )^{sc}=\\& iG\sqrt{N}\alpha_H(a_Ma_M+a_M^{\dagger}a_M^{\dagger}-a_M^{\dagger}a_M+a_C^{\dagger}a_C  + a_Ca_C + a_C^{\dagger}a_C^{\dagger} )^{sc},\\
        &\frac{\partial}{\partial s}(2a_M^{\dagger}a_M - a_M^{\dagger}a_M^{\dagger}-a_Ma_M )^{sc}= -2iG\sqrt{N}\alpha_H(a_M^{\dagger}a_C^{\dagger}-a_Ma_C+a_M^{\dagger}a_C - a_C^{\dagger}a_M )^{sc},
    \end{split}
\end{equation}

\begin{equation}
    \begin{split}
        &\frac{\partial}{\partial s}\delta(2a_C^{\dagger}a_C+ a_C^{\dagger}a_C^{\dagger} +a_Ca_C )\\&= -w_12iG\sqrt{N}\alpha_H(a_M^{\dagger}a_C^{\dagger}-a_Ma_C+a_M^{\dagger}a_C - a_C^{\dagger}a_M )^{sc} \\&+ 2iG\sqrt{N}\alpha_H\delta(a_M^{\dagger}a_C^{\dagger}-a_Ma_C+a_M^{\dagger}a_C - a_C^{\dagger}a_M ) \\&+ 2iG\sqrt{N}(a_M^{\dagger\ sc}a_C^{\dagger\ sc}\delta b-\delta b^{\dagger}a_M^{sc}a_C^{sc}+a_M^{\dagger\ sc}\delta ba_C^{sc} - a_C^{\dagger\ sc}\delta b^{\dagger}a_M^{sc}),   
    \end{split}
\end{equation}

\begin{equation}
    \begin{split}
        &\frac{\partial}{\partial s}\delta(a_M^{\dagger}a_C^{\dagger}-a_Ma_C + a_M^{\dagger}a_C - a_C^{\dagger}a_M )=\\& -w_1iG\sqrt{N}\alpha_H(a_Ma_M+a_M^{\dagger}a_M^{\dagger}-2a_M^{\dagger}a_M+2a_C^{\dagger}a_C  + a_Ca_C + a_C^{\dagger}a_C^{\dagger})^{sc} \\&+  iG\sqrt{N}\alpha_H\delta (a_Ma_M+a_M^{\dagger}a_M^{\dagger}-2a_M^{\dagger}a_M+2a_C^{\dagger}a_C  + a_Ca_C + a_C^{\dagger}a_C^{\dagger} )\\& +iG\sqrt{N}(a_M^{\dagger\ sc}a_M^{\dagger\ sc}\delta b-\delta b^{\dagger}a_M^{sc}a_M^{sc}-a_M^{\dagger\ sc}\delta ba_M^{sc} -a_M^{\dagger\ sc}\delta b^{\dagger}a_M^{sc} + a_C^{\dagger\ sc}a_C^{\dagger\ sc}\delta b^{\dagger} + \delta ba_C^{sc}a_C^{sc}- a_C^{\dagger\ sc}\delta b^{\dagger}a_C^{sc} + a_C^{\dagger\ sc}\delta ba_C^{sc}) ,
    \end{split}
\end{equation}

\begin{equation}
    \begin{split}
        &\frac{\partial}{\partial s}\delta(2a_M^{\dagger}a_M - a_M^{\dagger}a_M^{\dagger}-a_Ma_M )\\&=-w_12iG\sqrt{N}\alpha_H(a_M^{\dagger}a_C^{\dagger}-a_Ma_C+a_M^{\dagger}a_C - a_C^{\dagger}a_M )^{sc} \\&-2iG\sqrt{N}\alpha_H\delta(a_M^{\dagger}a_C^{\dagger}-a_Ma_C+a_M^{\dagger}a_C - a_C^{\dagger}a_M  ) \\&-2iG\sqrt{N}(a_M^{\dagger\ sc}a_C^{\dagger\ sc}\delta b^{\dagger}-\delta ba_M^{sc}a_C^{sc}+a_M^{\dagger\ sc}\delta b^{\dagger}a_C^{sc} - a_C^{\dagger\ sc}\delta b^{\dagger}a_M^{sc}),
    \end{split}
\end{equation}

Taking expectation value and noting \(f_1(s)=\braket{\delta( 2a_C^{\dagger}a_C - a_C^{\dagger}a_C^{\dagger}-a_Ca_C)}\), \(f_2(s)=\langle\delta(a_M^{\dagger}a_C^{\dagger}-a_Ma_C + a_M^{\dagger}a_C - a_C^{\dagger}a_M)\rangle\), \(f_3(s)=\langle\delta(2a_M^{\dagger}a_M - a_M^{\dagger}a_M^{\dagger}-a_Ma_M )\rangle\), we obtain the following set of equations
\begin{equation}
    \begin{split}
        \frac{\partial f_1(s)}{\partial s} &= 2iG\sqrt{N}\alpha_Hf_2(s)+2w_1G\sqrt{N}\alpha_H(\sinh(r)\cosh(r)-\sinh^2(r))\sin(2G\sqrt{N}\alpha_H s)\\&-\frac{G\sqrt{N}}{4\alpha_H}(-\sinh^2(r)\cosh^2(r)+3\sinh^3(r)\cosh(r)-2\sinh^4(r))(2\sin(2G\sqrt{N}\alpha_H s)-\sin(4G\sqrt{N}\alpha_H s)),\\
        \frac{\partial f_2(s)}{\partial s} &=iG\sqrt{N}\alpha_H(f_1(s)-f_3(s))-i4w_1G\sqrt{N}\alpha_H(\sinh^2(r)-\sinh(r)\cosh(r))\sin^2(G\sqrt{N}\alpha_H s)\\&-i\frac{G\sqrt{N}}{\alpha_H}(-\sinh^2(r)\cosh^2(r)+3\sinh^3(r)\cosh(r)-2\sinh^4(r))(2\cos^2(G\sqrt{N}\alpha_Hs)\sin^2(G\sqrt{N}\alpha_Hs)-\sin^2(G\sqrt{N}\alpha_Hs)),\\
        \frac{\partial f_3(s)}{\partial s} &= -2iG\sqrt{N}\alpha_Hf_2(s)-2w_1G\sqrt{N}\alpha_H(\sinh(r)\cosh(r)-\sinh^2(r))\sin(2G\sqrt{N}\alpha_H s)\\&+\frac{G\sqrt{N}}{4\alpha_H}(-\sinh^2(r)\cosh^2(r)+3\sinh^3(r)\cosh(r)-2\sinh^4(r))(2\sin(2G\sqrt{N}\alpha_H s)-\sin(4G\sqrt{N}\alpha_H s))
    \end{split}
\end{equation}
Now taking 
\begin{equation}
    \begin{split}
        w_1=\frac{1}{4\alpha_H^2}\frac{-\sinh^2(r)\cosh^2(r)+3\sinh^3(r)\cosh(r)-2\sinh^4(r)}{\sinh(r)\cosh(r)-\sinh^2(r)}
    \end{split}
\end{equation}
secular terms are eliminating, with the equations resulting in
\begin{equation}
    \begin{split}
        \frac{\partial f_1(s)}{\partial s} &= 2iG\sqrt{N}\alpha_Hf_2(s)-\frac{G\sqrt{N}}{4\alpha_H}(-\sinh^2(r)\cosh^2(r)+3\sinh^3(r)\cosh(r)-2\sinh^4(r))\sin(4G\sqrt{N}\alpha_H s),\\
        \frac{\partial f_2(s)}{\partial s} &=iG\sqrt{N}\alpha_H(f_1(s)-f_3(s))\\&-i\frac{2G\sqrt{N}}{\alpha_H}(-\sinh^2(r)\cosh^2(r)+3\sinh^3(r)\cosh(r)-2\sinh^4(r))\cos^2(G\sqrt{N}\alpha_Hs)\sin^2(G\sqrt{N}\alpha_Hs),\\
        \frac{\partial f_3(s)}{\partial s} &= -2iG\sqrt{N}\alpha_Hf_2(s)+\frac{G\sqrt{N}}{4\alpha_H}(-\sinh^2(r)\cosh^2(r)+3\sinh^3(r)\cosh(r)-2\sinh^4(r))\sin(4G\sqrt{N}\alpha_H s)
    \end{split}
\end{equation}
Using the appropriate initial conditions, one obtains
\begin{equation}
    \begin{split}
        f_1(s) &= -\frac{1}{2\alpha_H^2}(-\sinh^2(r)\cosh^2(r)+3\sinh^3(r)\cosh(r)-2\sinh^4(r))\cos(2G\sqrt{N}\alpha_H s)\sin^2(G\sqrt{N}\alpha_H s),\\
        f_2(s) &= -i\frac{1}{2\alpha_H^2}(\sinh^2(r)\cosh^2(r)-3\sinh^3(r)\cosh(r)+2\sinh^4(r))\sin(2G\sqrt{N}\alpha_H s)\sin^2(G\sqrt{N}\alpha_H s),\\
        f_3(s) &= \frac{1}{2\alpha_H^2}(\sinh^2(r)\cosh^2(r)-3\sinh^3(r)\cosh(r)+2\sinh^4(r))\cos(2G\sqrt{N}\alpha_H s)\sin^2(G\sqrt{N}\alpha_H s).
    \end{split}
\end{equation}

We can proceed in the same way for \(\braket{\Delta P^2}\), by taking the system of equations
\begin{equation}
    \begin{split}
        &\frac{\partial}{\partial t}(2a_C^{\dagger}a_C- a_C^{\dagger}a_C^{\dagger} - a_Ca_C )= i2G\sqrt{N}(-a_M^{\dagger}a_C^{\dagger}b+b^{\dagger}a_Ma_C+a_M^{\dagger}ba_C - a_C^{\dagger}b^{\dagger}a_M),\\
        &\frac{\partial}{\partial t}(-a_M^{\dagger}a_C^{\dagger}+a_Ma_C + a_M^{\dagger}a_C - a_C^{\dagger}a_M )=\\& iG\sqrt{N}(-a_M^{\dagger}a_M^{\dagger}b-b^{\dagger}a_Ma_M -a_M^{\dagger}ba_M -a_M^{\dagger}b^{\dagger}a_M - a_C^{\dagger}a_C^{\dagger}b^{\dagger} - ba_Ca_C+ a_C^{\dagger}b^{\dagger}a_C + a_C^{\dagger}ba_C ),\\
        &\frac{\partial}{\partial t}(2a_M^{\dagger}a_M + a_M^{\dagger}a_M^{\dagger} + a_Ma_M )= -2iG\sqrt{N}(-a_M^{\dagger}a_C^{\dagger}b+b^{\dagger}a_Ma_C+a_M^{\dagger}ba_C - a_C^{\dagger}b^{\dagger}a_M),
    \end{split}
\end{equation}

\begin{equation}
    \begin{split}
        &\frac{\partial}{\partial t}(2a_C^{\dagger}a_C- a_C^{\dagger}a_C^{\dagger} - a_Ca_C )^{sc}= i2G\sqrt{N}\alpha_H(-a_M^{\dagger}a_C^{\dagger}+a_Ma_C+a_M^{\dagger}a_C - a_C^{\dagger}a_M)^{sc},\\
        &\frac{\partial}{\partial t}(-a_M^{\dagger}a_C^{\dagger}+a_Ma_C + a_M^{\dagger}a_C - a_C^{\dagger}a_M )^{sc}=\\& iG\sqrt{N}\alpha_H(-a_M^{\dagger}a_M^{\dagger}-a_Ma_M -a_M^{\dagger}a_M -a_M^{\dagger}a_M - a_C^{\dagger}a_C^{\dagger} - a_Ca_C+ a_C^{\dagger}a_C + a_C^{\dagger}a_C )^{sc},\\
        &\frac{\partial}{\partial t}(2a_M^{\dagger}a_M + a_M^{\dagger}a_M^{\dagger} + a_Ma_M )^{sc}= -2iG\sqrt{N}\alpha_H(-a_M^{\dagger}a_C^{\dagger}b+b^{\dagger}a_Ma_C+a_M^{\dagger}ba_C - a_C^{\dagger}b^{\dagger}a_M)^{sc},
    \end{split}
\end{equation}

\begin{equation}
    \begin{split}
        &\frac{\partial}{\partial s}\delta(2a_C^{\dagger}a_C- a_C^{\dagger}a_C^{\dagger} -a_Ca_C )\\&= -w_22iG\sqrt{N}\alpha_H(-a_M^{\dagger}a_C^{\dagger}+a_Ma_C+a_M^{\dagger}a_C - a_C^{\dagger}a_M )^{sc} \\&+ 2iG\sqrt{N}\alpha_H\delta(-a_M^{\dagger}a_C^{\dagger}+a_Ma_C+a_M^{\dagger}a_C - a_C^{\dagger}a_M ) \\&+ 2iG\sqrt{N}(-a_M^{\dagger\ sc}a_C^{\dagger\ sc}\delta b+\delta b^{\dagger}a_M^{sc}a_C^{sc}+a_M^{\dagger\ sc}\delta ba_C^{sc} - a_C^{\dagger\ sc}\delta b^{\dagger}a_M^{sc}),   
    \end{split}
\end{equation}

\begin{equation}
    \begin{split}
        &\frac{\partial}{\partial s}\delta(-a_M^{\dagger}a_C^{\dagger}+a_Ma_C + a_M^{\dagger}a_C - a_C^{\dagger}a_M )=\\& -w_2iG\sqrt{N}\alpha_H(-a_Ma_M-a_M^{\dagger}a_M^{\dagger}-2a_M^{\dagger}a_M+2a_C^{\dagger}a_C  - a_Ca_C - a_C^{\dagger}a_C^{\dagger})^{sc} \\&+  iG\sqrt{N}\alpha_H\delta (-a_Ma_M-a_M^{\dagger}a_M^{\dagger}-2a_M^{\dagger}a_M+2a_C^{\dagger}a_C  - a_Ca_C - a_C^{\dagger}a_C^{\dagger} )\\& +iG\sqrt{N}(-a_M^{\dagger\ sc}a_M^{\dagger\ sc}\delta b-\delta b^{\dagger}a_M^{sc}a_M^{sc} -a_M^{\dagger\ sc}\delta ba_M^{sc} -a_M^{\dagger\ sc}\delta b^{\dagger}a_M^{sc} - a_C^{\dagger\ sc}a_C^{\dagger\ sc}\delta b^{\dagger} - \delta ba_C^{sc}a_C^{sc}+ a_C^{\dagger\ sc}\delta b^{\dagger}a_C^{sc} + a_C^{\dagger\ sc}\delta ba_C^{sc}) ,
    \end{split}
\end{equation}

\begin{equation}
    \begin{split}
        &\frac{\partial}{\partial s}\delta(2a_M^{\dagger}a_M + a_M^{\dagger}a_M^{\dagger} + a_Ma_M )\\&= w_22iG\sqrt{N}\alpha_H(-a_M^{\dagger}a_C^{\dagger}+a_Ma_C+a_M^{\dagger}a_C - a_C^{\dagger}a_M )^{sc} \\&- 2iG\sqrt{N}\alpha_H\delta(-a_M^{\dagger}a_C^{\dagger}+a_Ma_C+a_M^{\dagger}a_C - a_C^{\dagger}a_M ) \\&- 2iG\sqrt{N}(-a_M^{\dagger\ sc}a_C^{\dagger\ sc}\delta b+\delta b^{\dagger}a_M^{sc}a_C^{sc}+a_M^{\dagger\ sc}\delta ba_C^{sc} - a_C^{\dagger\ sc}\delta b^{\dagger}a_M^{sc}),   
    \end{split}
\end{equation}

once again, we take expectation values, noting \(g_1(s)=\braket{\delta( 2a_C^{\dagger}a_C + a_C^{\dagger}a_C^{\dagger}+a_Ca_C)}\), \(g_2(s)=\langle\delta(-a_M^{\dagger}a_C^{\dagger}+a_Ma_C + a_M^{\dagger}a_C - a_C^{\dagger}a_M)\rangle\), \(g_3(s)=\langle\delta(2a_M^{\dagger}a_M + a_M^{\dagger}a_M^{\dagger}+a_Ma_M )\rangle\), we obtain the following set of equations

\begin{equation}
    \begin{split}
        \frac{\partial g_1(s)}{\partial s} &= 2iG\sqrt{N}\alpha_Hg_2(s)+2w_2G\sqrt{N}\alpha_H(\sinh(r)\cosh(r)+\sinh^2(r))\sin(2G\sqrt{N}\alpha_H s)\\&-\frac{G\sqrt{N}}{4\alpha_H}(\sinh^2(r)\cosh^2(r)+3\sinh^3(r)\cosh(r)+2\sinh^4(r))(2\sin(2G\sqrt{N}\alpha_H s)-\sin(4G\sqrt{N}\alpha_H s)),\\
        \frac{\partial g_2(s)}{\partial s} &=iG\sqrt{N}\alpha_H(g_1(s)-g_3(s))-i4w_2G\sqrt{N}\alpha_H(\sinh^2(r)+\sinh(r)\cosh(r))\sin^2(G\sqrt{N}\alpha_H s)\\&+i\frac{G\sqrt{N}}{\alpha_H}(+\sinh^2(r)\cosh^2(r)+3\sinh^3(r)\cosh(r)+2\sinh^4(r))(2\cos^2(G\sqrt{N}\alpha_Hs)\sin^2(G\sqrt{N}\alpha_Hs)-\sin^2(G\sqrt{N}\alpha_Hs)),\\
        \frac{\partial g_3(s)}{\partial s} &= -2iG\sqrt{N}\alpha_Hg_2(s)-2w_2G\sqrt{N}\alpha_H(\sinh(r)\cosh(r)+\sinh^2(r))\sin(2G\sqrt{N}\alpha_H s)\\&+\frac{G\sqrt{N}}{4\alpha_H}(\sinh^2(r)\cosh^2(r)+3\sinh^3(r)\cosh(r)+2\sinh^4(r))(2\sin(2G\sqrt{N}\alpha_H s)-\sin(4G\sqrt{N}\alpha_H s)),
    \end{split}
\end{equation}
and, in this case, taking
\begin{equation}
    \begin{split}
        w_2=\frac{1}{4\alpha_H^2}\frac{\sinh^2(r)\cosh^2(r)+3\sinh^3(r)\cosh(r)+2\sinh^4(r)}{\sinh(r)\cosh(r)+\sinh^2(r)},
    \end{split}
\end{equation}
we obtain the result
\begin{equation}
    \begin{split}
        g_1(s) &= -\frac{1}{2\alpha_H^2}(\sinh^2(r)\cosh^2(r)+3\sinh^3(r)\cosh(r)+2\sinh^4(r))\cos(2G\sqrt{N}\alpha_H s)\sin^2(G\sqrt{N}\alpha_H s),\\
        g_2(s) &= -i\frac{1}{2\alpha_H^2}(\sinh^2(r)\cosh^2(r)+3\sinh^3(r)\cosh(r)+2\sinh^4(r))\sin(2G\sqrt{N}\alpha_H s)\sin^2(G\sqrt{N}\alpha_H s),\\
        g_3(s) &= \frac{1}{2\alpha_H^2}(\sinh^2(r)\cosh^2(r)+3\sinh^3(r)\cosh(r)+2\sinh^4(r))\cos(2G\sqrt{N}\alpha_H s)\sin^2(G\sqrt{N}\alpha_H s).
    \end{split}
\end{equation}

\begin{figure}[h]
\centering
    \includegraphics[width=0.45\textwidth]{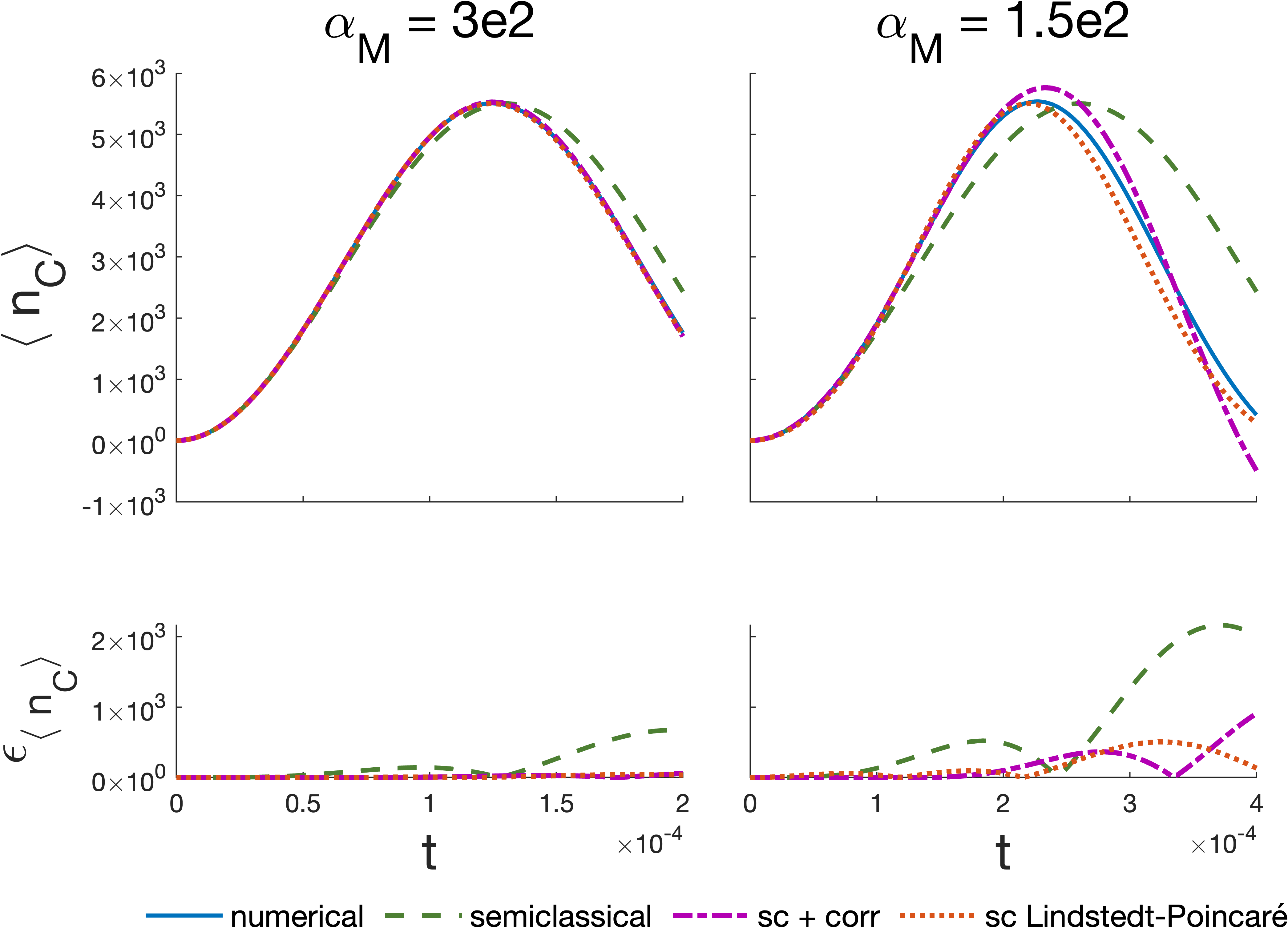}
    \includegraphics[width=0.45\textwidth]{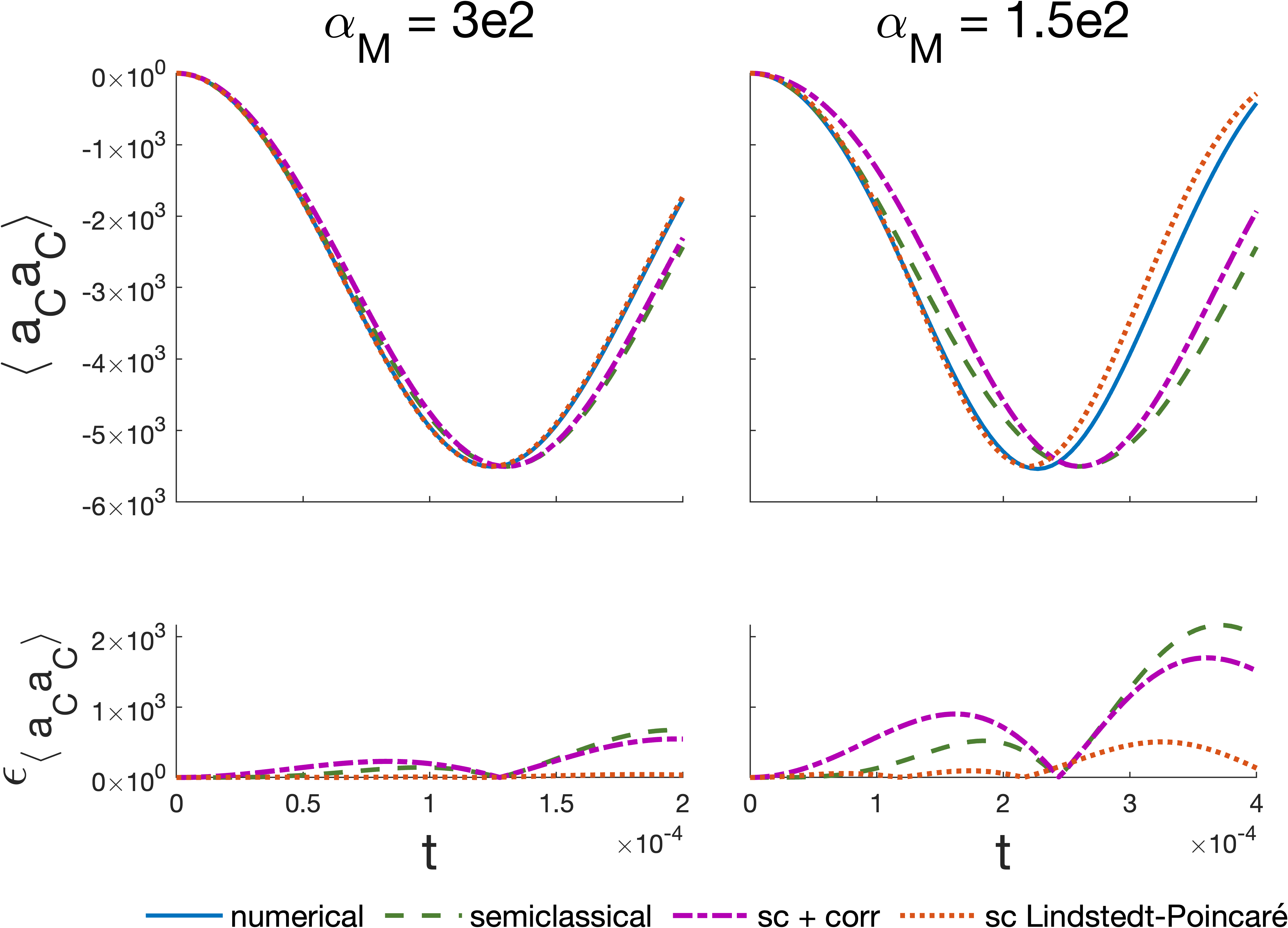}
\caption{Expected value of the number of converted photons (left) for the numerical simulations, the semiclassical approximation and the semiclassical approximation with corrections to first order, and the semiclassical approximation with first order corrections given by the Lindstedt-Poincaré method, and error (right) of the semiclassical and corrected semiclassical approximations. The left panels for each magnitude have \(\alpha_H=3\times10^2\) and the right ones, \(\alpha_H=1.5\times 10^{2}\). The parameters used are \(N=1.8\times 10^{18}\), \(G=3\times 10^{-8}\) Hz, \(r=5\). }
\label{sc_corr_renorm}
\end{figure}

\begin{figure}[h]
\centering
    \includegraphics[width=0.45\textwidth]{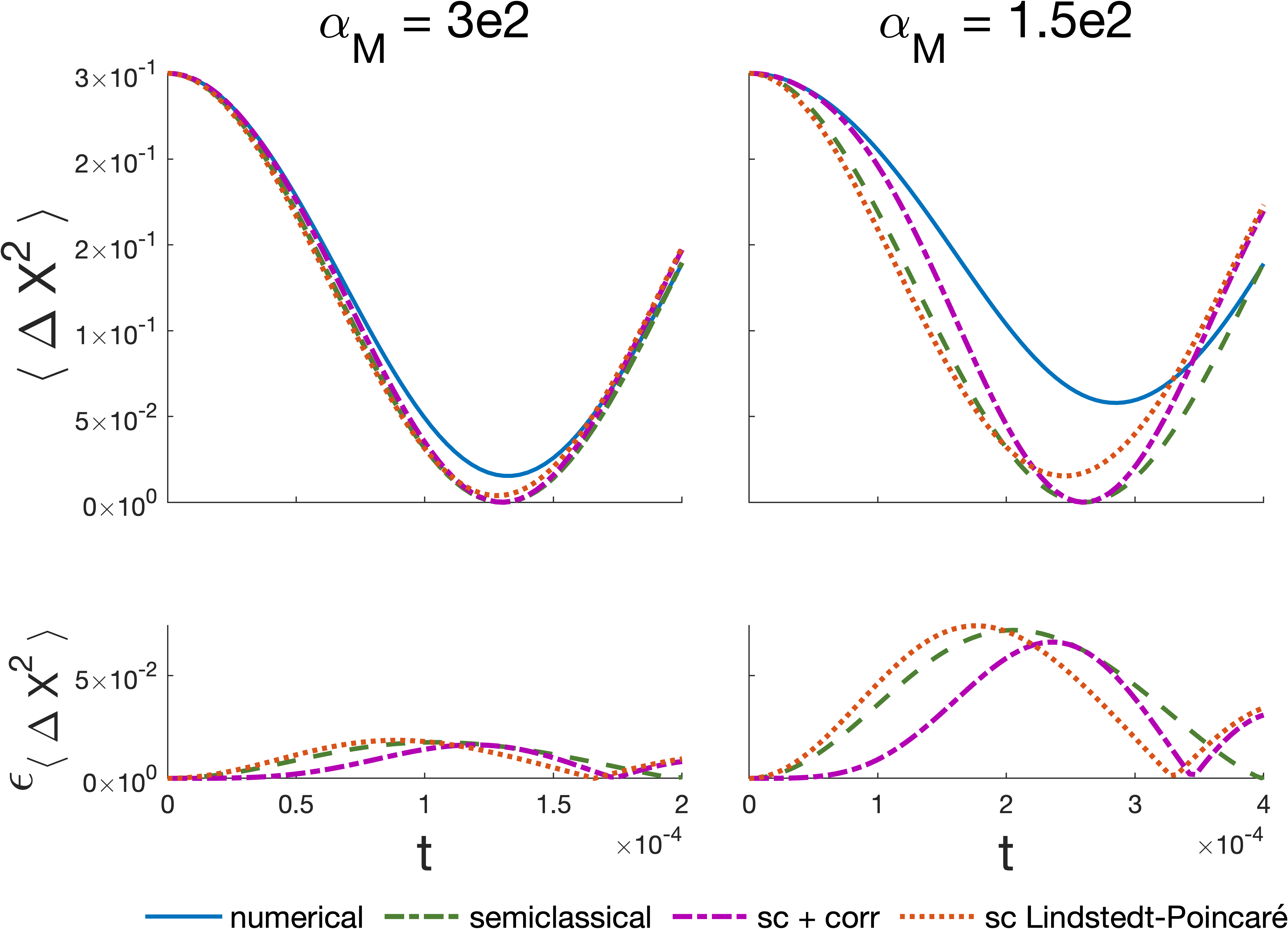}
    \includegraphics[width=0.45\textwidth]{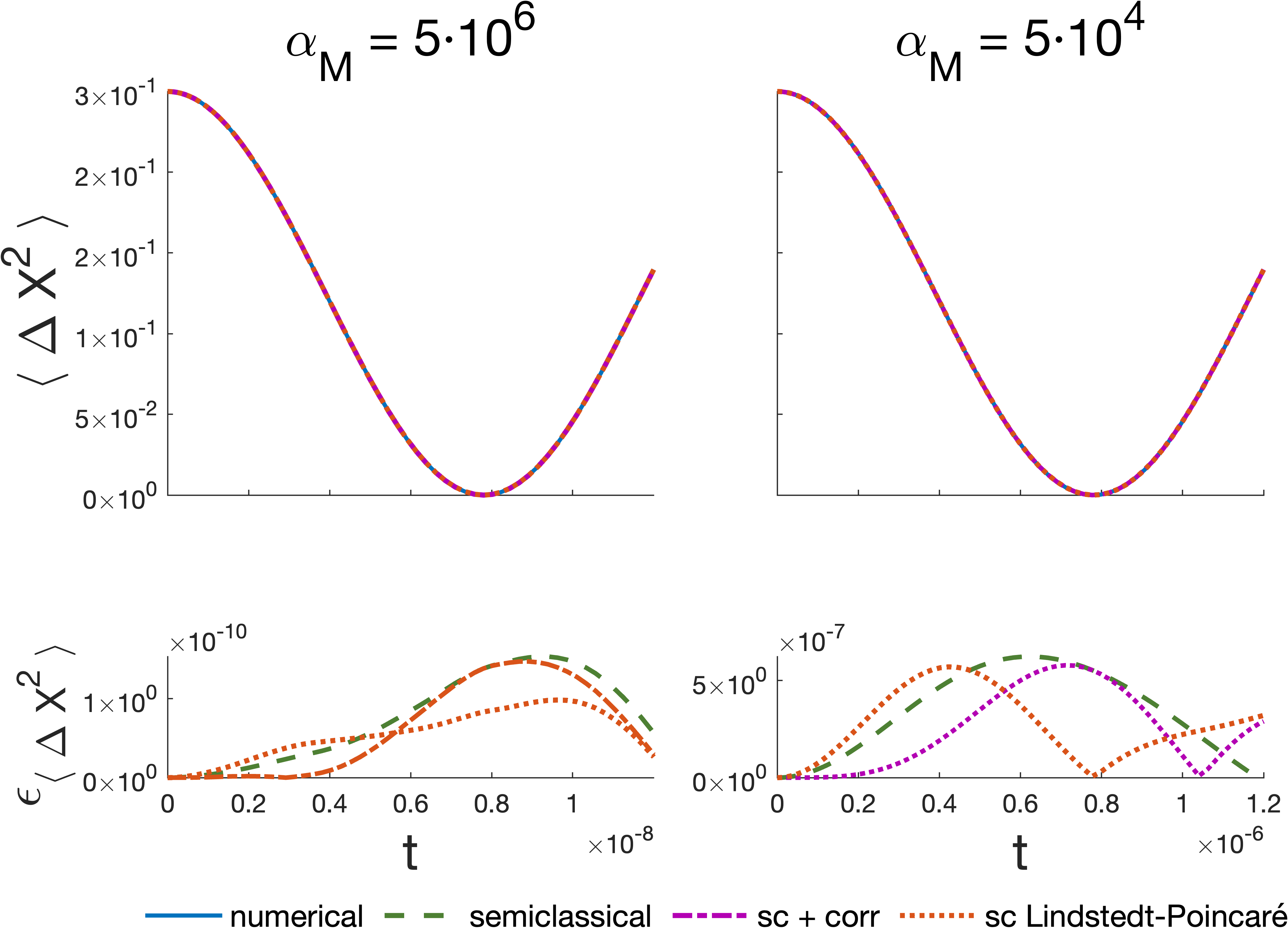}
\caption{ Expected value of \(\braket{\Delta X^2}\) for \(\alpha_H=3\times10^{2},\ 10^{2}\) (left) and for \(\alpha_H=5\times10^{6},\ 5\times10^{4}\) (right) for the numerical simulations, the semiclassical approximation and the semiclassical approximation with corrections to second order, and the semiclassical approximation with first order corrections given by the Lindstedt-Poincaré method, and error (top right) of the semiclassical and corrected semiclassical approximations. The parameters used are \(N=1.8\times 10^{18}\), \(G=3\times 10^{-8}\) Hz, \(r=5\). }
\label{sc_corr_renorm_variances}
\end{figure}

In Fig.\ref{sc_corr_renorm} and Fig.\ref{sc_corr_renorm_variances}, we show a comparison of the different semiclassical results (the semiclassical solutions, the semiclassical solutions with a first order naive perturbation theory correction, and the the semiclassical solutions with a first order correction given by the Lindstedt-Poincaré method). This last method is less accurate for short times, however, it is more successful at predicting the value of the minima reached by the squeezed quadrature and it prevents the unphysical results induced by the secular terms appearing in naive perturbation theory.

\subsubsection{Upper bound for squeezing transfer}
The results obtained in Sec.~\ref{Lindstedt_Poincare} allow us to obtain an upper bound for the amount of squeezing that can be transferred to the frequency converted mode in this type of setting. In Eq.~\eqref{LindstedtPoincare_result_1}, we can express the trigonometric functions evaluated at \(t_{\text{min}}=G\sqrt{N}\alpha_H\pi/2\) as 
\begin{equation}
    \begin{split}
        &\cos(\pi + w_1\pi)=-\cos(2w_1)\approx -1+\frac{\pi^2}{2}w_1^2 + \mathcal{O}(e^{2r}\alpha_H^{-4}),
    \end{split}
\end{equation}
were we have performed a Taylor series expansion around \(0\).  Using the relation \(\sin^2(\theta)=1/2-1/2\cos(2\theta)\),  we find that the minimum value of the quadrature reached can be approximated as
\begin{equation}\label{LindstedtPoincare_bound_calc}
    \begin{split}
        \braket{\Delta X^2}_{\text{min}}&\approx \frac{1}{4}(1+(e^{-2r}-1)(1-\pi^2w_1^2/4))
        \\&-\frac{1}{8\alpha_H^2}(-\sinh^2(r)\cosh^2(r)+3\sinh^3(r)\cosh(r)-2\sinh^4(r))(-1+\pi^2w_1^2/2)(1-\pi^2w_1^2/4)\\&\approx \frac{e^{-2r}}{4}+\frac{e^{2r}}{64\alpha_H^2},
    \end{split}
\end{equation}
were we have used that the leading order term in powers of \(e^{r}\) of \((-\sinh^2(r)\cosh^2(r)+3\sinh^3(r)\cosh(r)-2\sinh^4(r))\) is \(e^{2r}/8\).

\end{document}